# Non-Bloch skin effect of graphene ribbons with Tan–Bo hopping

Maolin Bo*, Xiang Chen,Yaorui Tan, Xiaowu Yang, Yunhu Zhu, Zhongkai Huang, Chuang Yao

Key Laboratory of Extraordinary Bond Engineering and Advanced Materials Technology (EBEAM), Chongqing, School of Materials Science and Engineering, Yangtze Normal University, Chongqing 408100, China

*Corresponding author: Maolin Bo (E-mail address: bmlwd@yznu.edu.cn)

## Abstract

The Tan–Bo hopping $t = \varphi(w)\, e^{-(r-r_0)/\lambda}$, with $\varphi(w) = A + B/w$, offers a materials-based route to non-Hermitian graphene ribbons. At $B = 0$, the model reduces to isotropic graphene, while a finite $B$ introduces direction-dependent hopping and gives rise to a non-Bloch skin effect. At a fixed ribbon momentum, the zigzag-generalized Brillouin zone is a circle, and the skin length follows analytically as $\xi = 1/|\ln R|$. For equal bond lengths and $D = 0$, the edge-hugging winding window first closes at $|B| = B^* = |A||w|/\sqrt{2} = 2.812$ eV for both signs of $B$, and an interior with winding $-1$ enters again at $|B| = 11.236$ eV. The strain axis controls the skin length: the 6% zigzag axis strain lengthens the skin from $11.1$ to $14.7$ dimer lines, whereas the same armchair-axis strain shortens it to $10.5$ lines. At equal bond length, K and K′ are Dirac points of geometric multiplicity 2 at $\boldsymbol{B} = \boldsymbol{0}$. For $\boldsymbol{B} \neq \boldsymbol{0}$ each is a second-order exceptional point, with $\boldsymbol{H}^{\boldsymbol{2}} = \boldsymbol{0}$ and $\boldsymbol{H} \neq \boldsymbol{0}$. The two-dimensional spectrum still contains $E = 0$, so the point gap about zero stays closed and the line gap on the real axis stays closed. These results provide a design basis for non-Hermitian skin devices tunable by strain and orientation on photonic or circuit graphene platforms, where edge-energy accumulation and chiral edge states can be reconfigured for directional transport.

# I. Introduction

The open-boundary spectrum of a non-Hermitian lattice cannot be obtained simply by replacing the boundary conditions in the Bloch Hamiltonian. The Bloch phase is replaced by a complex amplification factor, and the spectrum is fixed by a generalized Brillouin zone (GBZ) [1, 2].. Yao and Wang showed that for the nonreciprocal Su–Schrieffer–Heeger (SSH) chain, the open-boundary spectrum lies on a circle in the complex plane, and a single imaginary gauge transformation returns it to the real axis [1]. Yokomizo and Murakami generalized the construction to one-dimensional chains, where the GBZ is defined by the locus $|\beta_M| = |\beta_{M+1}|$of the sorted roots of the characteristic equation [2]. Okuma et al. traced the skin effect to the point-gap winding of the periodic spectrum and showed that the states pinned at $E = 0$ on an open chain are selected by chiral symmetry [3].These results depend on the structure of the Bloch matrix rather than on the microscopic origin of the non-Hermiticity.

Graphene and honeycomb lattices provide a platform for examining these questions in a materials setting[4]. The Hermitian zigzag ribbon carries zero-energy edge states for $|k_x|a/\pi > 2/3$ [5], and uniaxial strain opens a bulk gap only above approximately 20%, only along the zigzag axis, and only after the Dirac cones have merged [6]. Nonreciprocal honeycomb lattices, rhombus circuits, photonic graphene quantum dots, graphene circuits, hybrid skin-topological phases, and synthetic-frequency and gain–loss lattices have also reported skin effects[7-10], corner modes, or selective accumulation of edge states[11-19]. In solvable models, however, the hoppings are usually assigned manually, so the non-Hermiticity is introduced by construction and its microscopic origin is left unspecified. If the hopping is determined by the bond direction, the non-Hermiticity becomes a property of the geometry, and switching off the modulation returns the model to ordinary graphene. This paper studies the skin length, the edge window, and the strain response for such a Tan–Bo hopping; because the zero-energy edge modes and bulk accumulation are controlled by different conditions, they can be tuned separately.

All numbers below come from direct diagonalization of the Hamiltonian and can be compared with scanning tunneling measurements of edge states in graphene nanoribbons and with boundary accumulation observed in circuit and waveguide experiments [20-22]. For the zigzag ribbon, at a fixed longitudinal momentum, the transverse factor satisfies a quadratic equation. Consequently, the GBZ is a circle, and the skin length is $\xi = 1/|\ln R|$ [23, 24]. For equal bond lengths the nominal Dirac point is a Jordan block at $\boldsymbol{E} = \mathbf{0}$ for every real $\boldsymbol{B} \neq \mathbf{0}$, and the two-dimensional bands stay closed there. Section III B assembles that $\mathbf{2} \times \mathbf{2}$ matrix. The cuts used there are a complex gap of $\mathbf{10^{-4}}$ eV, a right-eigenvector overlap of 0.99, and a phase rigidity of 0.05. The edge-hugging window first closes at $|B| = 2.812$ eV and re-enters from the interior at $|B| = 11.236$ eV. Between these thresholds, the skin effect survives, and a finite ribbon hosts a chiral pair $\pm E$ inside the window. Rotating the lattice or applying strain along different directions changes $R$, thereby moving the skin edge and tuning the skin length[24, 25]; the hybrid prescription is retained as a separate comparison.

## II. Model and method

### A. Lattice, hopping, and strain

The lattice constant is $a = 2.46$ Å. With an $A$ sublattice site at the origin, the three nearest-neighbor bond vectors are

$$\delta_1 = \left(\frac{a}{2}, \frac{a}{2\sqrt{3}}, 0\right), \quad \delta_2 = \left(-\frac{a}{2}, \frac{a}{2\sqrt{3}}, 0\right), \quad \delta_3 = \left(0, -\frac{a}{\sqrt{3}}, 0\right). \qquad (1)$$

The equilibrium bond length is $r_0 = a/\sqrt{3} = 1.420$ Å. The zigzag ribbon is periodic along $x$ and has open boundaries along the layer index $n = 0, \ldots, N - 1$, with a spacing of $\sqrt{3}a/2 = 2.130$ Å between neighboring dimer lines; each dimer line contains two orbitals, $A_n$ and $B_n$. The Hamiltonian contains only nearest-neighbor terms,

$$H = \sum_{\langle i,j \rangle} t_{ij}\, c_i^\dagger c_j, \qquad (2)$$

where $t_{ij}$ denotes the hopping energy between sites $i$ and $j$, and $c_i^\dagger$ and $c_j$ are the corresponding creation and annihilation operators. The hopping takes the Tan–Bo model form[26]:

$$t(\boldsymbol{d}) = \varphi(w)\, e^{-(r - r_0)/\lambda}, \quad \varphi(w) = \frac{Aw + B}{Cw + D}, \quad w = \frac{X + iY}{r_* - Z}, \qquad (3)$$

where $\boldsymbol{d} = (X, Y, Z)$ denotes the bond vector, $r = |\boldsymbol{d}|$ is the bond length, $\lambda$ is the bond-length decay scale, $r_*$ is a reference length that makes $w$ dimensionless, $A$ and $B$ are energy parameters, and $C$ and $D$ are dimensionless parameters. In this paper, we take $A = -2.8$ eV, $C = 1$, $D = 0$, $\lambda = 0.5$ Å, and $r_* = 1$ Å, so that $\varphi(w) = A + B/w$; this map has a pole at $w = 0$. Throughout, numerical values of $B$ are in eV. Because $w$ is defined with respect to the laboratory axes, rotating the crystal while keeping the Bloch phase unchanged changes $\varphi(w)$ and, consequently, the spectrum. At $B = 0$, the eigenvalues are invariant under such a rotation. By contrast, $B \neq 0$, the radius, the critical momentum, and the non-Hermitian residual associated with $\delta_3$ all vary with the rotation angle, as quantified in **Sec. III E**.

The reverse bond corresponds to $\varphi(-w) = A - B/w$. The Hermitian condition is $t(-\delta) = t(\delta)^*$, and we call $|t(-\delta) - t(\delta)^*|$ the non-Hermitian residual. Because $w$ is purely imaginary for $\delta_3$, this bond has zero residual for real $B$, so the non-Hermiticity resides only on $\delta_1$ and $\delta_2$. The three hoppings at equilibrium and $B = -1.5$ eV are listed in **Table 1**.

At $B = -3$ eV, the slanted-bond residual rises to *3.656* eV, while $\delta_3$ remains strictly reciprocal; at $B = 0$, all three hoppings equal $-2.798$ eV.

Uniaxial zigzag strain is described by the deformation gradient

$$F = \mathrm{diag}(1 + \epsilon, 1 - \nu\epsilon), \qquad \nu = 0.165, \qquad (4)$$

where $\epsilon$ is the strain along the zigzag axis, and $\nu$ is the Poisson ratio; each bond vector is replaced by $F \cdot \delta_j$. Since $F \cdot \delta_3$ remains along $y$, $\delta_3$ stays reciprocal for real $B$.

The comparison Hamiltonian uses the Pereira bond stretches[27]:

$$\ell_1 = \ell_2 = 1 + \frac{(3 - \nu)\epsilon}{4}, \quad \ell_3 = 1 - \nu\epsilon, \qquad (5)$$

$$t_{\mathrm{P},j} = t_0 e^{-\beta(\ell_j - 1)}, \quad t_0 = -2.8\ \mathrm{eV},\ \beta = 3.37, \qquad (6)$$

where $\ell_j$ denotes the relative stretch of bond $j$, $t_{\mathrm{P},j}$ is the corresponding Pereira hopping, $t_0$ is the zero-strain hopping, and $\beta$ is a dimensionless decay constant, to be distinguished from the amplification factor $\beta$ introduced below. Bonds $\delta_1$ and $\delta_2$ share $\ell_1$, and $\delta_3$ uses $\ell_3$. The hybrid hopping is

$$t^{\mathrm{hybrid}}(\pm \delta_j) = \frac{\varphi(\pm w_j)}{\varphi_{\mathrm{eq}}(w_j)}\, t_{\mathrm{P},j}, \qquad (7)$$

where $w_j$ is evaluated on the deformed bond and $\varphi_{\mathrm{eq}}$ on the undeformed bond. For $B \neq 0$, the $\epsilon \to 0$ limit of **Eq. (7)** does not recover **Eq. (3)**. In this limit, each forward bond is normalized to $-2.8$ eV, and the complex reference factor gives $\delta_3$ a nonreciprocal residual of approximately $1.98$ eV. Therefore, every strain curve below is computed within a single prescription; at $B = 0$, both prescriptions reduce to the Hermitian, reciprocal case with $R = 1$.

## B. Bloch matrix and generalized Brillouin zone

The basis is ordered as $(A_0, B_0, \ldots, A_{N-1}, B_{N-1})$, so the matrix is $2N \times 2N$. In the figures, $N = 50$. Within one dimer line,

$$\begin{aligned} u(k_x) &= t(\delta_1)e^{-ik_x\delta_{1x}} + t(\delta_2)e^{-ik_x\delta_{2x}}, \\ v(k_x) &= t(-\delta_1)e^{+ik_x\delta_{1x}} + t(-\delta_2)e^{+ik_x\delta_{2x}}, \end{aligned} \qquad (8)$$

where $k_x$ is the longitudinal momentum along the ribbon and $\delta_{jx}$ is the $x$ component of the bond vector. Neighboring dimer lines are connected by $\delta_3$, which links $A_n$ to $B_{n-1}$:

$$p = t(\delta_3)e^{-ik_x\delta_{3x}}, \quad q = t(-\delta_3)e^{+ik_x\delta_{3x}}. \qquad (9)$$

A bulk state is expressed as $\psi_n = \beta^n \phi$, where $\beta$ is the amplification factor per dimer line, and $\phi = (\phi_A, \phi_B)^T$ contains the sublattice components. The two components satisfy

$$\left(u + \frac{p}{\beta}\right)\phi_B = E\phi_A, \quad (v + q\beta)\phi_A = E\phi_B. \qquad (10)$$

Eliminating $\phi$ gives

$$(uq)\beta^2 + (uv + pq - E^2)\beta + pv = 0. \qquad (11)$$

The product of the two roots, $pv/(uq)$, is independent of the energy $E$. When the two roots have equal moduli, they lie on the same circle,

$$|\beta| = R(k_x) = \sqrt{\left|\frac{pv}{uq}\right|}, \qquad (12)$$

which is the GBZ. For a nearest-neighbor zigzag ribbon, the characteristic polynomial is quadratic; thus, the number of finite roots is $M = 1$, and the GBZ is a circle. Different $k_x$ give a family of concentric circles, and $R = 1$ returns the ordinary Bloch phase. When $uq \to 0$ or $pv \to 0$, the equation degenerates and **Eq. (12)** no longer applies; in the Hermitian limit, this occurs at $k_x = \pm \pi/a$, so the spectra are plotted only for $|k_x a/\pi| \leq 0.97$. The open-boundary continuum is obtained by mapping this circle into the energy plane. When the winding is nonzero, an additional pair of near-zero eigenvalues splits off from the continuum.

The skin length is defined as

$$\xi = \frac{1}{|\ln R|}. \qquad (13)$$

For $R < 1$, right eigenvectors accumulate at $n = 0$, whereas for $R > 1$, they accumulate at $n = N - 1$. The line density decays as $R^{2n}$; accordingly, its density decay length is $\xi/2$. As $u/v$ and $p/q$ are two independent nonreciprocal ratios, a single imaginary gauge transformation can eliminate only one of them. Consequently, the open-boundary eigenvalues are generally complex.

**Fig. 1** draws this circle at $B = -1.5$ eV and $k_x a/\pi = 0.85$, where $R = 0.914$. The dashed circle $|\beta| = 1$ represents the periodic boundary condition along the dimer lines, whereas the solid circle is the GBZ $|\beta| = R$. The two roots of **Eq. (11)** have equal modulus and both lie on the solid circle. For $R < 1$, the factor $R^{2n}$ decays from the edge $n = 0$ that is missing $\delta_3$, whereas for $R > 1$, the circle lies outside the unit circle, and the decay is counted from $n = N - 1$.

## C. Winding numbers and edge modes

Writing $\beta = Re^{i\phi}$ and letting $\phi$ run from 0 to $2\pi$ counterclockwise, the image of $f_{\text{fwd}}(\beta) = u + p/\beta$ is a circle centered at $u$ with radius $|p|/R$, and its winding about the origin is

$$w(k_x) = \frac{1}{2\pi i} \oint_{|\beta|=R} \mathrm{d} \ln f_{\text{fwd}}(\beta). \qquad (14)$$

Since $E^2 = f_{\text{fwd}} f_{\text{bwd}}$, where $f_{\text{bwd}}(\beta) = v + q\beta$, this integral is exactly the winding about $E = 0$ under chiral symmetry. The winding $w$ can take the values 0 or $-1$, and $w = -1$ if and only if

$$|u||v| < |p||q|. \qquad (15)$$

The equality condition defines the critical line, recorded as $|w| = 0$ in the figures. Similarly, the winding of $f_{\text{bwd}}$ is $+1$ or 0, and $w(f_{\text{bwd}}) = -w(f_{\text{fwd}})$ always holds. On the GBZ, $\det H = -f_{\text{fwd}} f_{\text{bwd}}$, so the two windings sum to zero; however, this sum does not determine the skin direction.

The point-gap winding on the periodic circle is defined as

$$W(E_{\text{ref}}) = \frac{1}{2\pi i} \oint_{|\beta|=1} \mathrm{d} \ln \det[H(\beta) - E_{\text{ref}}], \qquad (16)$$

where $E_{\text{ref}}$ denotes the reference energy. For the cell order $(A_n, B_n)$ traversed counterclockwise, $W = +1$ corresponds to right eigenvectors at $n = 0$ and $W = -1$ to right eigenvectors at $n = N - 1$; the reference energy need only lie inside the periodic spectral loop. For example, at $B = -3$ eV and $k_x a/\pi = 0.650$, the radius is $R = 0.832$, and the image energy $4.976 - 2.467i$ eV lies at approximately 0.47 eV away from the periodic spectrum, giving $W = +1$. The origin lies outside the loop, so $W = 0$. After $k_x$ changes sign, $R = 1.202$, and the conjugate reference point gives $W = -1$.

The condition $|w(f_{\mathrm{fwd}})| = 1$ counts the pair $\pm E$ that splits off from the continuum at finite width but does not distinguish whether this pair becomes a simple or a defective zero mode as $N \to \infty$. For a semi-infinite ribbon open at $n = 0$, the right eigenstate at $E = 0$ lies on the A sublattice and obeys $\psi_A(n+1) = -(v/q)\psi_A(n)$, with the normalizability condition $|v| < |q|$; for a ribbon open inward from $n = N - 1$, the right eigenstate lies on the B sublattice and obeys $\psi_B(n) = -(p/u)\psi_B(n-1)$, with the decay condition $|u| < |p|$. Since $|p| = |q|$ when $\delta_3$ is reciprocal, an open winding window always makes the A-end solution normalizable, whereas the B-end condition is independent of it. Among 97 equally spaced momenta in the positive half zone, the window at $B = -1.5$ eV contains 28 points, of which 24 are normalizable at both ends and 4 are normalizable only at the A end. The re-entry window at $B = -13$ eV contains 20 points, all of which are normalizable only at the A end.

At finite width, chiral symmetry $\sigma_z H \sigma_z = -H$ (with $\sigma_z$ the Pauli matrix) gives a pair $\pm E$, and the second right eigenstate is the chiral partner of the same A-edge mode. As the width increases, the two right vectors become parallel; for $R < 1$ and $B \neq 0$, both are concentrated on the A sublattice at $n = 0$, while the left eigenvectors remain on the B sublattice at $n = N - 1$ as the biorthogonal partners of this edge mode [7]. After QR orthonormalization of the two right vectors, the effective matrix in the invariant subspace is $\begin{pmatrix} E & c \\ 0 & -E \end{pmatrix}$, with the other off-diagonal entry below $10^{-14}$ eV. When both ends are normalizable, $|c|$ decreases with the width, and both singular values tend to zero. When only the A end is normalizable, the winding remains $-1$, $|c|$ stays finite (approximately $1.5$ eV), and only one singular value tends to zero; this agrees with the defective zero mode found by Lee on another chiral chain [8]. The Jordan form at infinite width is not proved here.

At $B = 0$ and $\epsilon = 0$, $u = v = 2t\cos(k_x a/2)$ and $|p| = |q| = |t|$, so Eq. (15) is reduced to

$$\frac{|k_x|a}{\pi} > \frac{2}{3}, \qquad (17)$$

which is exactly the momentum window of the ordinary zigzag graphene edge state [5].

## III. Results and analysis

### A. The Dirac point becomes a Jordan block

We begin with the nominal Dirac point $K = (4\pi/(3a), 0)$. At this point, the phases of the three nearest-neighbor bonds are $e^{-i2\pi/3}$, $e^{i2\pi/3}$, and 1. The isotropic part and the forward part proportional to $B$ cancel exactly. Consequently, as long as the bond lengths remain at equilibrium, $f_{\mathrm{fwd}}(K) = 0$ holds for any real $B$. The backward sum, however, does not cancel completely and still leaves a finite value. Define $\gamma = \exp\left[-\left(a/\sqrt{3} - r_0\right)/\lambda\right]$. The three backward phases then add up to a purely imaginary number:

$$f_{\mathrm{bwd}}(K) = -i\frac{3B}{|w|}\gamma, \qquad |w| = \frac{a/\sqrt{3}}{r^*}. \qquad (18)$$

The modulus of $f_{\mathrm{bwd}}(K)$ is $3|B|\gamma/|w|$. At equilibrium, $|w| = 1.42028$; thus, for $B = -0.75$, $-1.5$, and $-3$ eV, the moduli are 1.583, 3.167, and 6.333 eV, respectively. Summing the three bonds directly reproduces **Eq. (18)** exactly. Thus, in the sublattice basis, the Bloch Hamiltonian is written as

$$H(K) = \begin{pmatrix} 0 & 0 \\ f_{\mathrm{bwd}} & 0 \end{pmatrix}. \qquad (19)$$

As long as $B \neq 0$, this is a Jordan block at $E = 0$: the algebraic multiplicity is 2, and the geometric multiplicity is 1. For $B = 0$, $f_{\mathrm{bwd}}$ also vanishes, and the model returns to an ordinary Dirac point; the two-dimensional bands therefore remain closed at $K$ for every $B$.

**Fig. 2** shows the same Hamiltonian on a lattice periodic in both directions, along the path $\Gamma$–$K$–$M$–$\Gamma$. Here, $\Gamma$–$K$ follows $k_y = 0$ to the corner $K = (4\pi/(3a), 0)$, $K$–$M$ follows the Brillouin-zone boundary, and $M$–$\Gamma$ goes from an edge center back to the zone center. The real and imaginary parts are plotted separately, with the two branches being $\pm E$. For $B = 0$, the imaginary part vanishes along the entire path, and the real part touches zero at $K$; for $B \neq 0$, the real and imaginary parts still touch zero simultaneously at $K$. The other valley, $K'$, obtained by a $60^\circ$ rotation, also lies at $E = 0$. At $M = \left(\pi/a, \pi/(\sqrt{3}a)\right)$, the gap remains open: for $B = -1.5$ eV, the eigenvalues are $\pm(2.491 + 0.775i)$ eV; for $B = -3$ eV, they are $\pm(2.683 + 2.877i)$ eV. At $\Gamma$, the eigenvalues are $\pm 8.395$ eV for all three values of $B$. On the $\Gamma$–$K$ segment, the eigenvalues at $|k_x|a/\pi = 2/3$ for $B = -1.5$ eV are $\pm(5.620 - 1.577i)$ eV, and those at the zone boundary $|k_x|a/\pi = 1$ are $\pm(2.938 - 1.741i)$ eV. For $B = -3$ eV, the maximum of $|\mathrm{Im}\, E|$ still occurs on this segment, reaching 3.407 eV at $|k_x|a/\pi = 0.876$.

The ribbon period along $x$ is $a$, so $4\pi/(3a)$ and $-2\pi/(3a)$ differ only by a reciprocal lattice vector $2\pi/a$. After folding the nominal $K$ into the first ribbon zone, its position is recorded as $|k_x|a/\pi = 2/3$, which is exactly the boundary of the winding window at $B = 0$; the $K$ point drawn in Fig. 2 lies at $|k_x|a/\pi = 4/3$. For $B = -1.5$ eV, the unit-circle energy image at the ribbon momentum $|k_x|a/\pi = 2/3$ passes through $E = 0$, with a minimum modulus below $10^{-7}$ eV. At the same momentum, the minimum modulus of the GBZ energy image is 0.86 eV. This zero-energy Jordan block is therefore an exception that exists only under periodic boundary conditions: $E = 0$ belongs to the two-dimensional spectrum, so both the point gap at $K$ and the line gap on the real axis are closed, whereas the open-boundary continuum follows the GBZ energy image, which does not pass through zero.

The momentum used below to examine the skin effect is $k_x a/\pi = 0.85$. It lies simultaneously inside the $B = 0$ window and the $B = -1.5$ eV window, with the latter having a boundary at $k_c a/\pi = 0.707$. At this momentum, the minimum moduli of the unit circle and GBZ energy images are 1.53 eV and 1.81 eV, respectively. The transverse point gap is open, and the skin effect comes precisely from this one-dimensional gap. For $B = -3$ eV, the shortest skin length occurs at $k_x a/\pi = 0.650$, where the winding number is 0.

## B. Skin profiles and finite width

**Fig. 3** shows the full formula at $\epsilon = 0$. At $N = 50$ and $k_x a/\pi = 0.85$, the line density of the right eigenvectors is nearly uniform for $B = 0$. For $B = -1.5$ and $B = -3$ eV, it piles up on the $n = 0$ side, and the decay becomes steeper as $|B|$ increases. The corresponding radii and skin lengths are listed in **Table 2**, with lengths converted using the equilibrium spacing of 2.130 Å. Over the range $|k_x a/\pi| \leq 0.97$, the radius for $B = -3$ eV varies from 0.832 to 1.202, and the shortest skin length is 5.42 dimer lines (11.5 Å). The sign of $\ln R$ changes with $k_x$, so the skin edge also switches sides with the sign of $k_x$.

For $B = 0$, the continuum lies at the sample midline, and the two zero-energy modes are located near $n = 0$ and $n = 49$, respectively; for $B \neq 0$, the continuum and the near-zero pair both shift toward smaller $n$. **Fig. 3(d)** uses the momentum with the largest $|\ln R|$, namely $B = -3$ eV, $k_x a/\pi = 0.650$, and $R = 0.832$. At this point, the open-boundary eigenvalues for $N = 50$ lie on the GBZ energy image

and inside the periodic-boundary loop; the imaginary parts of these eigenvalues reach the order of eV, and the density centers of the right eigenvectors are distributed roughly between lines 0 and 10.

**Table 3** compares three widths at the same momentum and $B = -1.5$ eV. The analytic skin length is 11.13 dimer lines, and the fit to the mean line density stays close to this value. The median distance from the continuum to the GBZ energy image decreases as $N$ increases. It is $1.7 \times 10^{-2}$, $1.0 \times 10^{-2}$, and $6.3 \times 10^{-3}$ eV for $N = 30$, 50, and 80, respectively. The product of $N$ and this distance is approximately 0.50 eV, so the distance decreases as $1/N$. The modulus listed in the table is $|E|$ of the chiral pair $\pm E$, which is not zero at finite width.

The right eigenvectors are localized on the $n = 0$ side; the left eigenvectors are taken as the right eigenvectors of $H^\dagger$ and are localized on the $n = N - 1$ side. The right-vector center of the near-zero pair is at $n \approx 0.8$–1.0, and the left-vector center is at $n \approx N - 2$. **Fig. 3** plots the right eigenvectors; the biorthogonal local weight $\psi_L^* \psi_R$ is not a transport probability.

The four GBZs in **Fig. 4(a)** are all circles: for $B = 0$, the circle coincides with the unit circle, and for $B = -3$ eV, it shrinks to $R = 0.885$. **Fig. 5** shows the hybrid prescription at $B = -1.5$ eV and the same momentum; the radii for $\epsilon = 0$, 3%, 6%, and 12% are 1.775, 1.945, 2.189, and 3.300, respectively. The zero-strain circle here corresponds to $R = 1.775$, which belongs to a different Hamiltonian from the $R = 0.914$ circle at the same $B$ in **Fig. 4(a)**. For $B = -1.5$ eV, the skin in the full formula points toward $n = 0$, whereas the hybrid prescription points toward $n = N - 1$.

**Fig. 6** places the band-theory Brillouin zone and the GBZ side by side and plots the two bands on the same energy plane. The hexagon is the Brillouin zone of the two-dimensional lattice; the solid line is the $\Gamma$–$K$–$M$–$\Gamma$ path of **Fig. 2**, the dashed line is $\Gamma$–$K'$ toward the other valley, and the vertical dotted lines mark the first ribbon zone $|k_x|a/\pi = \pm 1$. At a fixed ribbon momentum, the transverse zone in band theory is the unit circle $|\beta| = 1$, while the GBZ is the circle $|\beta| = R$. At $k_x a/\pi = 0.85$, the minimum moduli of the unit circle and GBZ energy images are 1.53 eV and 1.81 eV, respectively; at $|k_x|a/\pi = 2/3$, the unit-circle image passes through $E = 0$, while the GBZ image is 0.86 eV away from zero, with $R = 0.924$.

## C. Strain along the two axes

The strain direction determines how the radius changes. Table 4 collects the zigzag-axis rows of the full formula at $B = -1.5$ eV and $k_x a/\pi = 0.85$, with the hybrid prescription listed alongside, and **Table 5** compares the two axes. Under 6% strain along the zigzag direction, $\xi$ increases from 11.1 to 14.7 dimer lines, and the critical momentum becomes $k_c a/\pi = \pm 0.588$; under 6% strain along the armchair direction, $\xi$ becomes 10.5 lines and the critical momentum becomes $\pm 0.783$. For $B = 0$, both directions keep $R = 1$. For the full formula at $B = 0$ and 6% strain, $k_c a/\pi = \pm 0.571$ along the zigzag direction and $\pm 0.723$ along the armchair direction. On the zigzag ribbon with equal bond lengths, $B \to -B$ leaves $R$ unchanged, keeps the right eigenvectors at $n = 0$, and turns the spectrum into its complex conjugate. On the armchair open boundary, $B = +1.5$ eV and $B = -1.5$ eV give the same minimum modulus; however, the accumulation end switches from $m = 0$ to $m = 17.55$. For the hybrid prescription at the same momentum and $B = -1.5$ eV, a 6% strain along the armchair direction changes $R$ from 1.775 to 1.717, and the winding at this momentum is 0.

The difference between the two directions in **Table 5** originates in the bond lengths. Since $\delta_3$ is reciprocal, $|p| = |q|$, and the radius can be written as $R = \sqrt{|v|/|u|}$. At $B = -1.5$ eV and zero strain, the slanted bond length is 1.420 Å, the forward and backward moduli are 3.750 eV and 1.957 eV, and the nonreciprocal residual is 1.828 eV. The modulus of $\delta_3$ is 2.991 eV. At $k_x a/\pi = 0.85$, $|v|/|u| = 0.836$, $|u||v| = 4.850$ $eV^2$, and $|p||q| = 8.945$ $eV^2$. After 6% strain along the zigzag direction, the slanted bond stretches to 1.481 Å, the residual drops to 1.577 eV, and $\delta_3$ shortens to 1.406 Å with its modulus rising to 3.080 eV. Consequently, $|v|/|u|$ rises to 0.873, so $R$ moves closer to 1 and the skin weakens, while $|u||v|$ drops to 3.005 $eV^2$, and $|p||q|$ rises to 9.487 $eV^2$, so the window widens. After applying 6% strain along the armchair direction, $\delta_3$ stretches to 1.506 Å, and its modulus drops to 2.505 eV, with a slanted-bond residual of 1.741 eV. At this point, $|v|/|u|$ drops to 0.826, the skin effect becomes slightly stronger, and $|p||q|$ drops to 6.274 $eV^2$, so the window narrows. For $B = 0$, the three bonds remain reciprocal, and both directions give $R = 1$.

When the bond lengths are equal, every bond shares the same distance factor; uniaxial zigzag or armchair strain still keeps the two slanted bonds equal, so $\lambda$ cancels from $R$: $\lambda = 0.3$, 0.5, and 0.8 Å give the same $R$ at $\epsilon = 0$ and 6%. At $B = -1.5$ eV and $k_x a/\pi = 0.85$ for the full formula, $\partial_\epsilon \ln R|_{\epsilon=0}$ is $+0.283$ along the zigzag direction and $-0.103$ along the armchair direction, corresponding to $dR/d\epsilon = +0.259$ and $-0.094$. The bond-length exponential contributes zero; the rest comes from $w$ ($+0.131$ and $-0.078$) and from the bond projection along the ribbon ($+0.153$ and $-0.025$). This window shift occurs on the same strain scale as the zigzag Dirac-cone merger threshold of approximately 23% given by Pereira, Castro Neto, and Peres. Here, $k_c$ follows the projection of the Dirac point into the one-dimensional Brillouin zone, while the two-dimensional bands remain closed at $K$ and $K'$.

At the same parameters $B = -3$ eV and $\epsilon = 0$, the two prescriptions differ: the hybrid prescription still has a window with $k_c a/\pi = \pm 0.894$, while the edge-hugging window of the full formula has already closed.

## D. Closing and re-entry of the winding window

**Fig. 7(a)** shows the winding of the full formula at zero strain. For $B = 0$, the steps lie at $\pm 2/3$; the roots of $|u||v| = |p||q|$ are $\pm 0.707$ at $B = -1.5$ eV and $\pm 0.959$ at $B = -2.8$ eV. For $B = -3$ eV, $|w| = 0$ over the entire one-dimensional Brillouin zone. For $w = -1$, the open chain has a $\pm E$ pair split off from the continuum at that $k_x$; for $w = 0$, the two eigenvalues of the smallest modulus remain in the continuum.

The edge-hugging window first closes at the zone boundary. At $k_x = \pm \pi/a$, the slanted-bond phases are $\pm i$, and the forward and backward amplitudes are equal:

$$u = v = i\gamma B\left(w_2^{-1} - w_1^{-1}\right). \qquad (20)$$

Here $\left|w_2^{-1} - w_1^{-1}\right| = \sqrt{3}/r$ with $r \equiv |w| = \left(a/\sqrt{3}\right)/r_*$, so

$$|u||v| = \gamma^2 \frac{3B^2}{r^2}, \qquad |p||q| = \gamma^2 \left(A^2 + \frac{B^2}{r^2}\right). \qquad (21)$$

The bond-length factor $\gamma$ cancels. Over the scanned range $|B| \leq 3$ eV, the minimum of $|u||v|$ always lies at $|k_x| = \pi/a$, so the window exists only when the inequality at the zone boundary is strict. The critical value is

$$|B| = B_* = \frac{|A|}{\sqrt{2}} |w| = 2.812 \text{ eV} \qquad (\epsilon = 0,\ D = 0). \qquad (22)$$

This condition involves $B^2$, so the critical points are $B = \pm B_*$. Just past $B_*$ and before re-entry, the isolated near-zero pair of the original window merges into the continuum; however, the skin effect persists.

Define $\theta = k_x a/2$, $\mu = \cos^2\theta$, and $y = B^2/(A^2|w|^2)$. For equal bond lengths and $D = 0$,

$$
\begin{aligned}
u/\gamma &= 2A\cos\theta - i\frac{B}{|w|}\left(\cos\theta + \sqrt{3}\sin\theta\right), \\
v/\gamma &= 2A\cos\theta - i\frac{B}{|w|}\left(\sqrt{3}\sin\theta - \cos\theta\right),
\end{aligned}
\tag{23}
$$

and $|p||q|/\gamma^2 = A^2 + B^2/|w|^2$. After eliminating $\gamma$, the condition $|u||v| = |p||q|$ becomes

$$
8(2\mu^2 - 3\mu + 1)y^2 + 2(-8\mu^2 + 12\mu - 1)y + (16\mu^2 - 1) = 0. \tag{24}
$$

Denote the left-hand side by $F(\mu, y)$. Only the region $F < 0$ is a winding window. At the zone boundary $\mu = 0$, the positive root is $y = 1/2$, corresponding to $|B| = B_*$. The re-entry point is the tangency where $F = 0$ and $\partial_\mu F = 0$ hold simultaneously, not a repeated root obtained by treating **Eq. (24)** as a quadratic in $y$. The tangency point satisfies

$$
\mu = \frac{1}{4} + \frac{\sqrt{6 + 2\sqrt{21}}}{8}, \qquad y = \frac{1}{2}\left(1 + \sqrt{\frac{-3(4\mu + 1)}{4\mu - 3}}\right). \tag{25}
$$

Substitution gives $\mu = 0.736781$ and $y = 7.982340$, with $|F| < 10^{-12}$ and $\partial_\mu F = 0$; the other root in $y$ at the same $\mu$ is $-0.966$, which is discarded. Thus, $k_x a/\pi = 0.343$ and $|B| = |A||w|\sqrt{y} = 11.236$ eV. At the zone boundary, $|u||v|/|p||q| = 3y/(1 + y)$; for $y > 1/2$, this ratio exceeds 1, so the zone boundary stays outside the window and the new window opens from the interior. Between $y = 1/2$ and this value, $F$ is positive for all $\mu \in [0,1]$; substituting the tangency point back into the amplitudes changes $|u||v| - |p||q|$ by less than $10^{-13}$ $eV^2$.

**Fig. 9** shows the closing and the re-entry on the $(B, k_x)$ plane for both signs of $B$: the edge window closes onto the zone boundary at $\pm B^*$, and the interior interval that re-enters at $|B| = 11.236$ eV first appears at $k_x a/\pi = 0.343$.

**Fig. 7(c)** shows the two right eigenvectors inside the window at $k_x a/\pi = 0.85$ and $N = 50$. For $B = 0$, they sit at $n = 0.28$ and $n = 48.6$, respectively. Chiral symmetry pairs the nonzero eigenvalues as $\pm E$. For $N = 16$, 30, 50, and 70 the moduli at $B = 0$ are $1.12 \times 10^{-5}$, $2.61 \times 10^{-10}$, approximately $10^{-16}$, and $10^{-18}$ eV, respectively. The last two values are already within the numerical noise of diagonalization. For $B = -1.5$ eV the line densities of the two modes coincide at $n = 0$, while the eigenvalues remain $\pm E$; at the same four widths, the moduli are $2.83 \times 10^{-2}$, $3.89 \times 10^{-4}$, $8.54 \times 10^{-7}$ and $1.87 \times 10^{-9}$ eV. From $N = 30$ to 70, the slope of $\ln|E|$ is approximately $-0.306$ per dimer line, corresponding to a length of approximately 3.3 lines, shorter than the bulk skin length $\xi = 11.13$. The overlap of the two right eigenvectors rises from 0.84 at $N = 16$ to 0.9996 at $N = 50$.

Here, the singular values are not the eigenvalues. For $N = 30$, the three smallest singular values are $1.1 \times 10^{-5}$, $1.6 \times 10^{-3}$, and 0.66 eV. For $N = 50$, they are $4.1 \times 10^{-9}$, $2.1 \times 10^{-5}$, and 0.61 eV. For $N = 80$, they are $2.9 \times 10^{-14}$, $3.2 \times 10^{-8}$, and 0.59 eV. From $N = 30$ to 80, the logarithmic slopes of the first two singular values are approximately $-0.396$ and $-0.216$ per dimer line, while the third stays near 0.6 eV. At these widths, the $\pm E$ states are distinct, each with algebraic and geometric multiplicity 1, and the multiplicity of $E = 0$ is 0. The $2 \times 2$ block spanned by the two smallest right singular vectors is the projection $V^\dagger HV$. Its diagonal entries are below $10^{-15}$ eV at these widths. For $N = 30$, 50, and 80, the larger off-diagonal entries are $5.5 \times 10^{-4}$, $7.3 \times 10^{-6}$, and $1.1 \times 10^{-8}$ eV, and the smaller ones are $3.9 \times 10^{-6}$, $1.4 \times 10^{-9}$, and $9.9 \times 10^{-15}$ eV, respectively, indicating that the matrix is close to $\begin{pmatrix} 0 & c \\ 0 & 0 \end{pmatrix}$. A unitary mixing of these two singular vectors changes the matrix elements, so the upper-triangular shape belongs to this singular basis; it is the finite-width form of a nearly defective block. The A-sublattice weights of the two right vectors are 0.919, 0.993, and 0.9998 for $N = 16$, 30, and 50, respectively. For $B = 0$ and $N = 50$, the two exact zero modes lie almost entirely on the B and A sublattices, respectively. **Fig. 7(b)** plots $|E|$ versus width.

**Fig. 8** shows the hybrid prescription, including the $\epsilon = 0$ row, and plots the winding at a fixed momentum. The reference momentum is $k_x a/\pi = 0.62$. For $B = 0$ and $\epsilon = 0$, this momentum is still outside the window, whose analytic boundary is $k_c a/\pi = 2/3$. The color map comes from a 601-point mesh; the 24% column places the boundary at the zone center, and the root-finding results are as follows. Zigzag strain drives $k_c$ toward the zone center:

$$
\begin{aligned}
\epsilon = 0: &\quad k_c a/\pi = 2/3, \\
3\%: &\quad k_c a/\pi = 0.619, \\
6\%: &\quad k_c a/\pi = 0.571, \\
12\%: &\quad k_c a/\pi = 0.470, \\
24\%: &\quad k_c a/\pi = 0.202.
\end{aligned}
$$

Thus, $k_c$ crosses 0.62 at approximately 3% strain. The larger $|B|$, the larger $k_c$; for $B = -3.5$ eV, $k_x a/\pi = 0.62$ enters the window only at $\epsilon = 14.5\%$. For $B = 0$ and 24% strain, the boundary is at 0.202, the window widens, and the winding at the zone center remains 0. The Poisson ratio is taken as the graphite value $\nu = 0.165$ and held fixed in the calculation. As in **Sec. III C**, this window shift occurs on the same strain scale as the zigzag Dirac-cone merger threshold of approximately 23%: $k_c$ follows the projection of the Dirac point into the one-dimensional Brillouin zone, while the two-dimensional bands remain closed at $K$ and $K'$.

## E. Rotating the laboratory axes

The variable $w$ is defined with respect to the laboratory $x$ and $y$ axes. Rotating the bond vectors and the wavevector together leaves the Bloch phase unchanged; what changes is $\varphi(w)$. For $B = 0$, the eigenvalue at the sampled momentum $(k_x, k_y) = (0.5,0.25)\pi/a$ stays at 6.381 eV.

For $B = -1.5$ eV, the eigenvalues at the same crystal momentum after rotations of $0^\circ$, $20^\circ$, $45^\circ$, and $60^\circ$ are $5.755 - 1.229i$, $5.379 - 0.939i$, $5.083 - 0.434i$, and $5.015 - 0.090i$ eV, respectively. At $60^\circ$, the original $\delta_1$ lies on a coordinate axis, and its non-Hermitian residual drops to 0.

At the ribbon momentum $k_x a/\pi = 0.85$ and $B = -1.5$ eV, the radii after rotations of $0^\circ$, $20^\circ$, $40^\circ$, and $60^\circ$ are 0.914, 1.016, 1.111, and 1.152, respectively; $R$ crosses 1 between $0^\circ$ and $20^\circ$, and the skin edge switches to the other side. Once $\delta_3$ leaves the $y$ axis, it is no longer reciprocal, with residuals of 0, 0.722, 1.357, and 1.828 eV, respectively. At the same $B$, $k_c a/\pi$ decreases from 0.707 to 0.527 at $60^\circ$. Fig. 10 plots the radius and the critical momentum against the rotation angle over the same range.

## F. Non-normality and biorthogonal weight

**Figs. 3–7** plot the right eigenvectors. The biorthogonal local weight is $\psi_L^*\psi_R$, normalized so that the sum of its real part equals 1; only this real part is used below, with $\psi_L^\dagger\psi_R = 1$. For the full formula at $B = -1.5$ eV, $k_x a/\pi = 0.85$ and $N = 50$, every eigenstate has its biorthogonal first moment at the midline $n = 24.5$. After averaging over all eigenstates, the weight on each dimer line is $1/50$. The ensemble right-vector center is at $n = 5.45$, and the ensemble left-vector center is at $n = 43.55$; the right and left vectors sit on opposite edges, as shown in **Fig. 12(a)**.

The Petermann factor of the near-zero mode is approximately $1.07 \times 10^4$, with a Euclidean overlap of only 0.0097 between the left and right vectors; a mid-spectrum state has approximately 157, and the state of largest modulus has approximately 11. At the same width, the factor of the smallest-modulus state at $k_x a/\pi = 0.20$, 0.50, 0.70, 0.75, and 0.95 is 1.14, 2.79, $1.15 \times 10^3$, $3.00 \times 10^4$, and 86, respectively. This factor is largest just inside the window, near $k_c a/\pi = 0.707$, and approaches 1 outside the window, as shown in **Fig. 11**. The two right vectors of the near-zero pair are nearly parallel. With a source placed at the midline $n = 25$ and energy $E = 0.2$ eV, the response $\left|(E - H)^{-1} f\right|^2$ is centered at $n = 23.7$ for $B = 0$ and at $n = 22.0$ for $B = -1.5$ eV, with a weight of only 0.0029 at $n = 0$, indicating that the response remains localized near the source.

At $B = -1.5$ eV, $k_x a/\pi = 0.85$, and $N = 40$, each bond amplitude is multiplied by an independent Gaussian factor. Among the 24 samples, for relative widths of 0, 1%, 3%, and 5%, the medians of the ensemble right-vector center are 5.35, 5.45, 5.79, and 6.52, respectively, while the minimum modulus stays near $2 \times 10^{-5}$ eV. Even with an amplitude disorder up to 5%, the skin remains on the $n = 0$ side. The median fitted skin lengths for the same samples are 11.0, 11.2, 11.7, and 14.1 dimer lines.

The right-vector line density of the near-zero mode is 0.547 at $n = 0$, and the left-vector line density is 0.547 at $n = 49$. The normalized biorthogonal local weight is 0.578 at both ends and $-0.184$ at $n = 2$ and $n = 47$, while the first moment remains 24.5, as shown in **Fig. 12(b)**. The right and left vectors sit on the two opposite edges, and their product pulls the first moment back to the midline.

## G. Armchair ribbon

The armchair ribbon is periodic along the armchair direction with a period of $L = \sqrt{3}a$ and open along $x$. Each unit cell of length $a$ contains four orbitals, in the order: A at $(0,0)$, B at $\left(0, -a/\sqrt{3}\right)$ folded back into the period, B at $\left(a/2, a/(2\sqrt{3})\right)$, and A at $\left(a/2, \sqrt{3}a/2\right)$. The matrix is $4M \times 4M$. Nearest neighbors connect only adjacent cells, and the intercell blocks have rank 2. The $\beta$ equation has six finite roots and two additional roots that are numerically zero. The skin lengths below are obtained by fitting the ensemble right-vector density rather than from **Eq. (13)**. For $B = 0$ and $k_y = 0$, the minimum modulus for cell numbers $M = 3m + 1$ is below $10^{-15}$ eV, and the center of this eigenstate lies at the ribbon midline; for $M = 19$, the center is at $m = 9$. This is the projection of the Dirac point at $k_y = 0$.

For $B \neq 0$, this zero-energy point is lifted. For $|B| = 0.10$ eV, both $M = 19$ and $M = 31$ give a minimum modulus of 0.106 eV. For $B = -1.5$ eV, $k_y = 0$, and $M = 19$, the minimum modulus is 1.669 eV, the ensemble right-vector density decays as $R^{2m}$ with $R = 0.539$, $\xi = 1.62$ cells (3.98 Å), and the center is at $m = 0.45$. For $B = +1.5$ eV, the minimum modulus is the same, and the center moves to $m = 17.55$. Increasing the width to $M = 31$ changes the minimum modulus to 1.653 eV. At the same parameters, if periodic boundary conditions are also used along $x$ with $M = 18$, the minimum modulus is $3.3 \times 10^{-8}$ eV; the periodic boundary samples $K$, whereas the open-boundary spectrum remains at a finite modulus. Sweeping $k_y$ from 0 to $\pi/L$, the lowest minimum modulus remains at $k_y = 0$, and the fitted radius stays near 0.54.

At the zigzag value $B_*$, the minimum modulus of this armchair ribbon is 3.325 eV, and the right vector sits at one end. For $B = -1.5$ eV, $k_y = 0$, and $M = 24$, the geometric mean of the moduli of the middle pair of $\beta$ roots lies between 0.487 and 0.522, with a median of 0.510; the fitted radius from the ensemble right-vector density is 0.539, and the $\xi$ above uses this fit. The minimum $|E|$ is taken from the finite open-boundary spectrum at $k_y = 0$: as $M$ increases from 19 to 31, it decreases from 1.669 eV to 1.653 eV. For the same armchair ribbon at $B = -1.5$ eV, $k_y = 0$, and $M = 19$, every eigenstate has its biorthogonal first moment at the midline $m = 9$, with a deviation below $10^{-10}$.

After applying strain to the armchair ribbon itself, $B = 0$ still gives $R = 1$. For $M = 19$ and $k_y = 0$, 3% and 6% strain along the armchair direction give minimum moduli of 0.197 eV and 0.015 eV, respectively. For $B = -1.5$ eV, 6% strain along the armchair direction in the full formula lowers the minimum modulus from 1.669 eV to 1.395 eV, with a fitted $\xi = 1.63$ cells; 6% strain along the zigzag direction gives a minimum modulus of 1.655 eV and $\xi = 1.65$ cells. For the hybrid prescription at $\epsilon = 0$ and $B = -1.5$ eV, the minimum modulus on the same ribbon is below $10^{-8}$ eV, the fitted $\xi$ is 6.42 cells, and the nonreciprocal residual of $\delta_3$ is 1.976 eV; adding 6% armchair-direction strain in this prescription results in a minimum modulus of 0.008 eV and $\xi = 3.33$ cells.

## H. Comparison with earlier work

**Tables 6** and **7** give an item-by-item numerical comparison with earlier work. As in the SSH chain, the GBZ here is a circle centered at the origin at fixed $k_x$; however, its radius is set by **Eq. (12)**, and two independent nonreciprocal ratios $u/v$ and $p/q$ coexist at the same momentum, so the open-boundary eigenvalues generally carry a nonzero imaginary part. The edge-hugging winding window first closes at $|B| = 2.812$ eV, corresponding to the critical point of $A + B/w$ for equal bond lengths and $|B| \leq 3$ eV; at $|B| = 11.236$ eV, an interior interval with winding $-1$ re-enters. For $B = 0$, the model returns to the Hermitian zigzag ribbon window $|k_x|a/\pi > 2/3$, with the two zero-energy modes on opposite edges; for $B \neq 0$, the near-zero pair moves to the same skin edge and becomes $\pm E$ at finite width. The bulk skin length shortens with $|B|$: at $k_x a/\pi = 0.85$, $B = -0.75$, $-1.5$, and $-3$ eV correspond to 22.9, 11.1, and 8.16 dimer lines, respectively. The armchair open boundary at $B = -1.5$ eV, $M = 19$, and $k_y = 0$ has a minimum modulus of 1.669 eV, which increases with $|B|$. The hybrid prescription defines a different Hamiltonian whose skin falls on the opposite end, and it cannot replace the window of the full formula.

## I. Other values of $D$

The radii at $D = 0.3$, 0.5, and 1 belong to a different family of Hamiltonians. With real coefficients, $\delta_3$ stays on the $y$ axis, and its residual remains zero; at $B = -1.5$ eV and $k_x a/\pi = 0.85$, these three values give $R = 0.870$, 0.964, and 1.386 with slanted residuals of 0.822, 0.129, and 1.830 eV, and the window edge is $k_c a/\pi = 0.663$ at $D = 0.5$. At $D = 1$ and $B = 0$, $\varphi(w) = Aw/(Cw + D)$ still depends on the bond direction, the three bonds are no longer equal, and the winding window is absent; at the same $D$ and $B = -1.5$ eV, the window edge is $k_c a/\pi = 0.769$. These few values show that the circle can survive a nonzero $D$ but do not establish the same window for a general fractional-linear map, and the closed form of $B^*$ holds only for $D = 0$ and equal bond lengths.

## J. Second-order exceptional points on the valleys

At K and K′ the nearest-neighbor terms of **Eq. (3)** are assembled into a $2 \times 2$ matrix. The calculation records the eigenvalues, the singular values, the right-eigenvector overlap, and the phase rigidity, at $B = 0$, $-1.5$, and $-3$ eV. The four recorded quantities are the complex gap $|E_+ - E_-|$, the geometric multiplicity, the algebraic multiplicity, and the right-eigenvector overlap, together with the phase rigidity. The cuts used are a complex gap of $10^{-4}$ eV, geometric multiplicity 1, algebraic multiplicity at least 2, right-eigenvector overlap 0.99, and phase rigidity 0.05. The phase rigidity is the modulus of the left–right overlap divided by the product of the two vector norms. The search uses a $49 \times 49$ mesh on the primitive-cell parallelogram, refines local minima of the complex gap, and assembles the matrix directly at K and K′.

At $B = 0$ both singular values at K lie below $10^{-15}$ eV and the rank is 0. The two right eigenvectors are orthogonal and their overlap is zero. Zero energy occurs twice, the geometric multiplicity is 2, and the phase rigidity is 1. At K′ the geometric multiplicity is 2 and the phase rigidity is 0.999. **In Table 8** the right-eigenvector overlap at that point is 0.039; the overlap from the same solve at K lies below $10^{-15}$.

At $B = -1.5$ eV the assembled matrix has one nonzero entry of modulus 3.167 eV, and the other off-diagonal entry lies below $10^{-15}$ eV. Then $H(K)^2 = 0$ and $H(K) \neq 0$. The singular values are 3.167 eV and 0. With a threshold of $10^{-8}$ eV the rank is 1. Both eigenvalues lie within $10^{-7}$ eV of zero, and the algebraic multiplicity is 2. The right-eigenvector overlap is 1 and the geometric multiplicity is 1. At K′ the two singular values are the same, and the nonzero entry sits in the other off-diagonal position. At $B = -3$ eV the nonzero singular value is 6.334 eV.

**Figure 13** shows the complex gap $|E_+ - E_-|$ near the valleys. The three columns are K at $B = -1.5$ eV, K′ at $B = -1.5$ eV, and K at $B = -3$ eV. The upper row is a regular hexagon whose vertices lie 0.10 Å$^{-1}$ from the center. The white dot is the minimum of the complex gap in that window, and in each panel it lies on the valley. The white line is the cut through that dot at fixed $k_y$. The lower row plots the cut over $\pm 0.012$ Å$^{-1}$ on a logarithmic axis. Table VIII lists these three points and adds K′ at $B = -3$ eV. The nonzero singular values are 3.167 eV or 6.334 eV, the rank is 1, and the right-eigenvector overlap is 1. The complex gap on the valleys runs from $1.1 \times 10^{-7}$ to $2.9 \times 10^{-7}$ eV, and the other off-diagonal entry lies below $10^{-15}$ eV. Along the cut the complex gap grows with distance from the valley. On a circle of radius 0.05 Å$^{-1}$ the minimum and maximum at $B = -1.5$ eV are 1.53 eV and 2.39 eV; at K for $B = -3$ eV they are 1.39 eV and 3.73 eV.

The $B = 0$ refinement falls on the two valleys. In **Table 9** the geometric multiplicity is 2 and the phase rigidity is 1. At $B = -1.5$ eV the refined mesh also gives two local minima, at fractional coordinates (0.627, 0.137) and (0.373, 0.510), both with complex gap 0.059 eV, right-eigenvector overlap 0.9998, and phase rigidity 0.018. Direct assembly at K and K′ for $B = -1.5$ eV and $B = -3$ eV gives four matrices of algebraic multiplicity 2, right-eigenvector overlap 1, and phase rigidity below $10^{-7}$. The complex gap on the valleys is of order $10^{-7}$ eV, and the residual off-diagonal entry lies below $10^{-15}$ eV.Moving a distance $q$ from K along $k_x$ produces a pair $\pm E$, listed in Table 10. At $q = 0.001$

Å $^{-1}$, $|E| = 0.1436$ eV and $|E|^2/q = 20.62$ eV$^2$ ·Å. At $q = 0.010$ Å$^{-1}$, $|E| = 0.4535$ eV and $|E|^2/q = 20.57$ eV$^2$ ·Å, and the right-eigenvector overlap is 0.960.

## IV. Conclusions

The Tan–Bo hopping $A + B/w$ turns the GBZ of a graphene zigzag ribbon into a circle, and the skin length can be written compactly as $\xi = 1/|\ln R|$. For equal bond lengths, K and K′ at $B = 0$ are Dirac points of geometric multiplicity 2 and phase rigidity 1. For $B \neq 0$ each is a second-order exceptional point at $E = 0$, with $H^2 = 0$ and $H \neq 0$. The two-dimensional spectrum still contains $E = 0$, so the point gap about zero stays closed and the line gap on the real axis stays closed. The four matrices assembled at $B = -1.5$ eV and $-3$ eV have geometric multiplicity 1, right-eigenvector overlap 1, and phase rigidity below $10^{-7}$. The complex gaps of order $10^{-7}$ eV in the table sit next to a residual off-diagonal entry. Away from K the energy splits as a square root along $k_x$.

For equal bond lengths, $K$ and $K'$ remain Jordan blocks at $E = 0$, so the zero-energy point gap stays closed. The edge-hugging winding window first closes at $|B| = 2.812$ eV and re-enters from the interior of the zone at $|B| = 11.236$ eV; between these two critical values, the skin effect persists. Inside the window, a finite-width ribbon hosts a pair of chiral edge states $\pm E$; when both ends are normalizable, both singular values tend to zero together as the width increases, whereas when only one end is normalizable, only one singular value tends to zero.

Rotating the lattice by $20°$ relative to the laboratory axis can push the radius across 1 and move the skin edge to the other side; applying strain along different directions can lengthen or shorten the skin. For the same hopping, the minimum modulus of the armchair open boundary increases with $|B|$. The hybrid prescription can push the skin to the opposite end. Changing the sign of $B$ leaves the zigzag ribbon radius unchanged and only turns the spectrum into its complex conjugate. These results provide a design basis for tuning the non-Hermitian skin effect via strain and lattice orientation on photonic or circuit graphene platforms, enabling reconfigurable edge-energy accumulation and directional transport.

# Figure captions

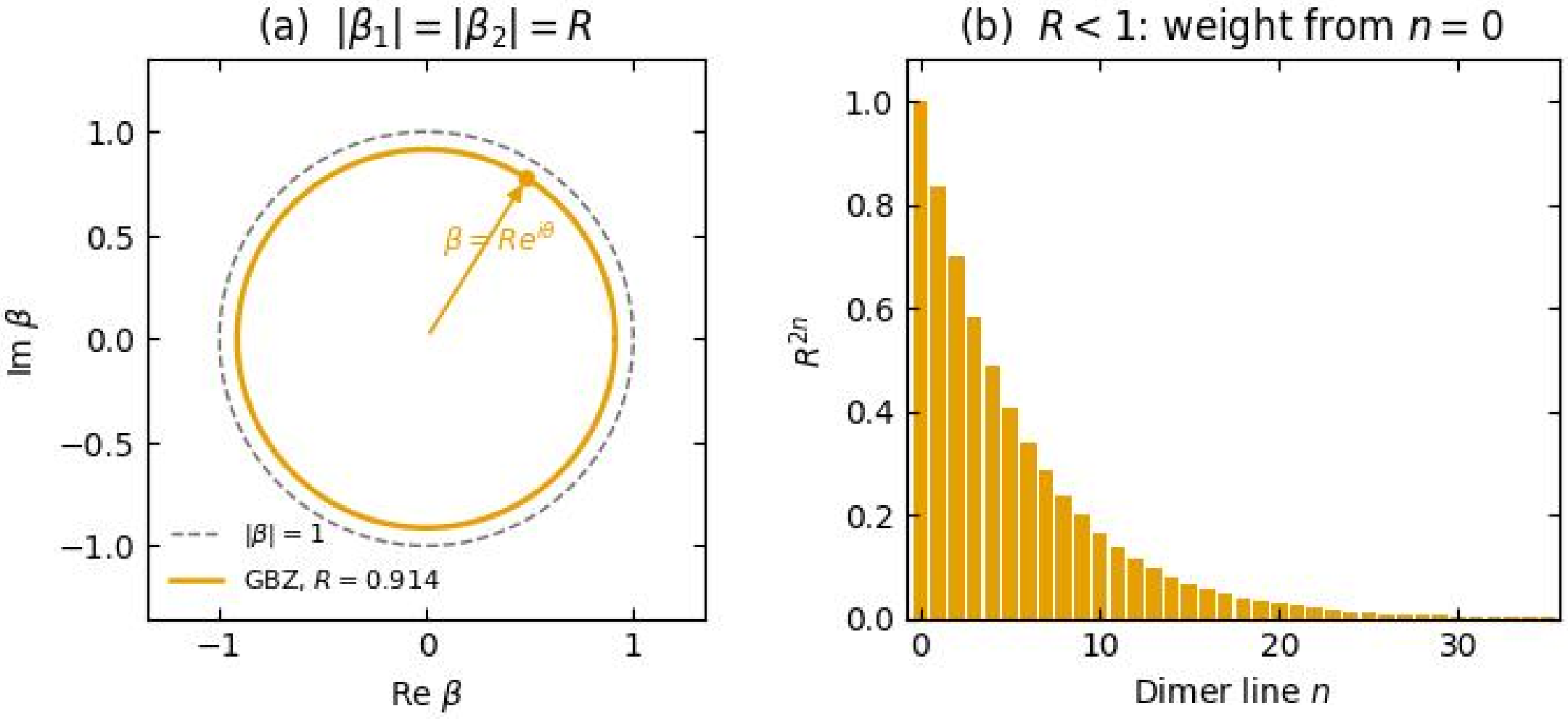

**FIG. 1** Generalized Brillouin zone at $\epsilon = 0$, $B = -1.5$ eV, and $k_x a/\pi = 0.85$ ($R = 0.914$). (a) Complex $\beta$ plane: dashed circle $|\beta| = 1$ (periodic along dimer lines), solid circle $|\beta| = R$ (GBZ); both roots have modulus $R$. (b) Density factor $R^{2n}$ decaying from the edge $n = 0$ that is missing $\delta_3$.

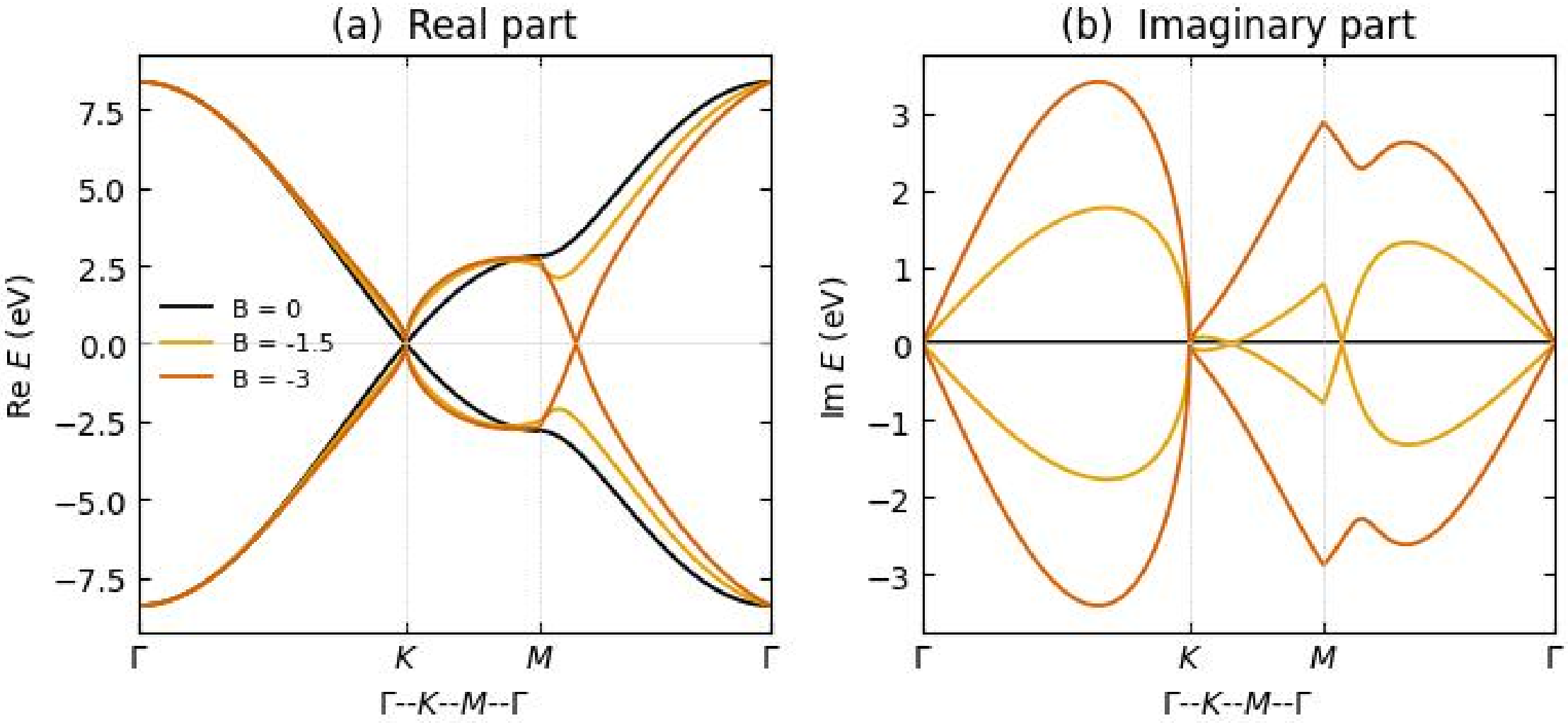

**FIG. 2** Two-dimensional periodic bands at $\epsilon = 0$ along $\Gamma$–$K$–$M$–$\Gamma$, with $B$ in eV. (a) Real part; (b) imaginary part. Branches are $\pm E$. $\Gamma$–$K$ follows $k_y = 0$, $K$–$M$ follows the zone boundary, and $M$–$\Gamma$ returns from an edge center to the zone center. Both $K$ and $K'$ lie at $E = 0$. At $B = -1.5$ eV, $M$ is at $\pm (2.491 + 0.775i)$ eV.

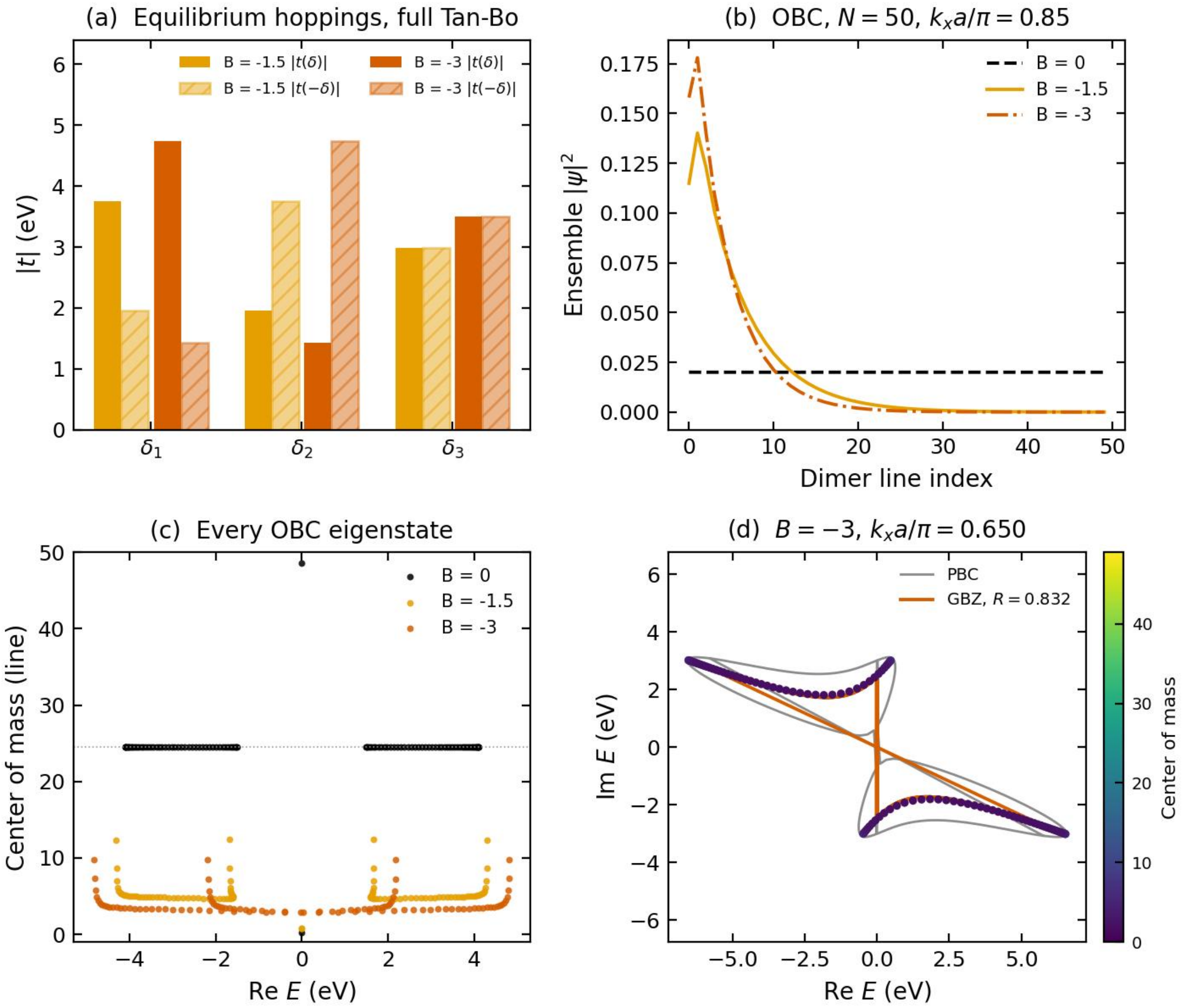

**FIG. 3** Right eigenvectors at $\epsilon = 0$, with $B$ in eV. (a) Forward modulus $|t(\delta)|$ (solid) and backward modulus $|t(-\delta)|$ (hatched) at $B = -1.5$ and $-3$. The two directions of $\delta_1$ $and$ $\delta_2$ are interchanged; both directions of $\delta_3$ equal 2.991 eV at $B = -1.5$. (b) Mean line density at $N = 50$, $k_xa/\pi = 0.85$. At $B = 0$, each line is $1/50$; at $B = -1.5$ and $-3$, the density decays from $n = 0$ as $R^{2n}$, with $R = 0.914$ and $0.885$. (c) Density center versus $\mathrm{Re}E$; the dotted line is the midline $n = 24.5$. (d) Strongest skin at $B = -3$, $k_xa/\pi = 0.650$, and $R = 0.832$. Gray: unit-circle image; orange: GBZ image. The open-boundary eigenvalues for $N = 50$ lie on the orange curve. Color: right-vector center, 0–49.

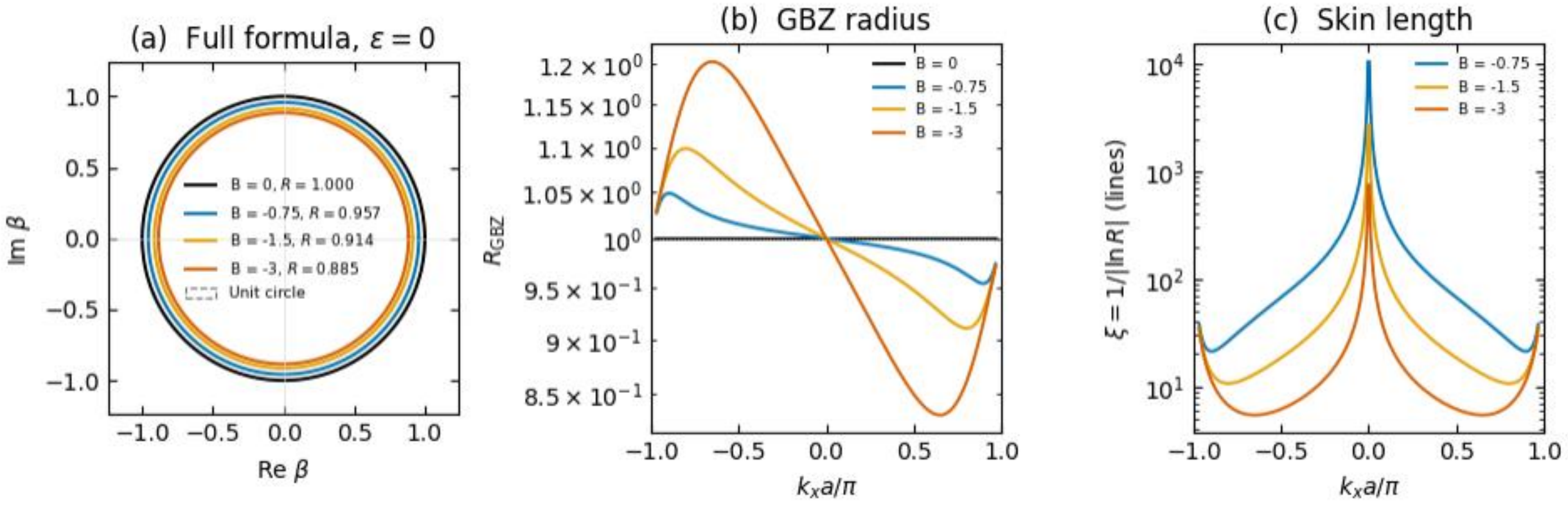

**FIG. 4** GBZ at $\epsilon = 0$. (a) $k_x a/\pi = 0.85$; radii at $B = 0, -0.75, -1.5, and -3$ eV are 1, 0.957, 0.914, and 0.885. Dashed curve: unit circle. (b),(c) Radius and skin length for $|k_x a/\pi| \leq 0.97$, logarithmic axes.

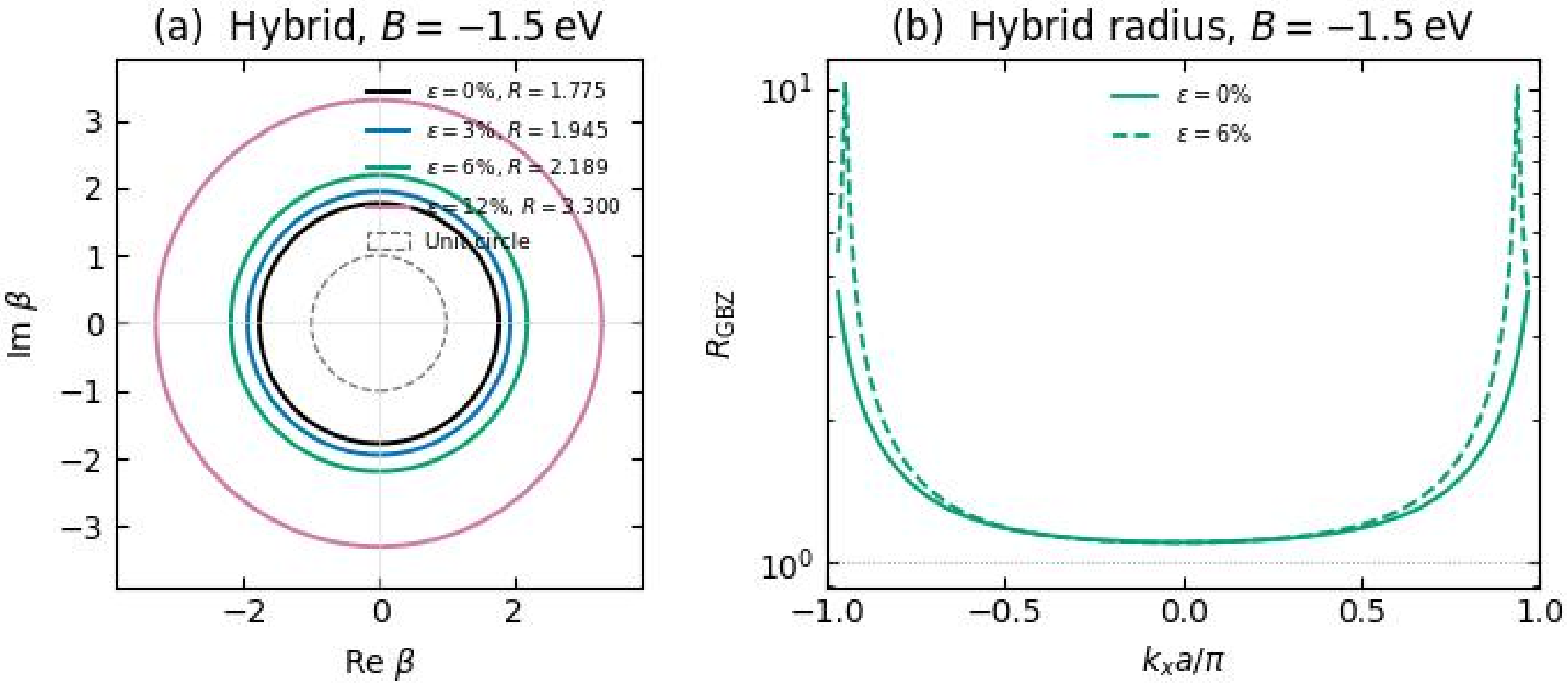

**FIG. 5** GBZ of the hybrid prescription at $B = -1.5$ eV. (a) $k_x a/\pi = 0.85$; radii at strains 0, 3%, 6%, and 12% are 1.775, 1.945, 2.189, and 3.300, all exceeding 1, so the skin sits at $n = N - 1$. (b) Radius versus $k_x$, logarithmic axis.

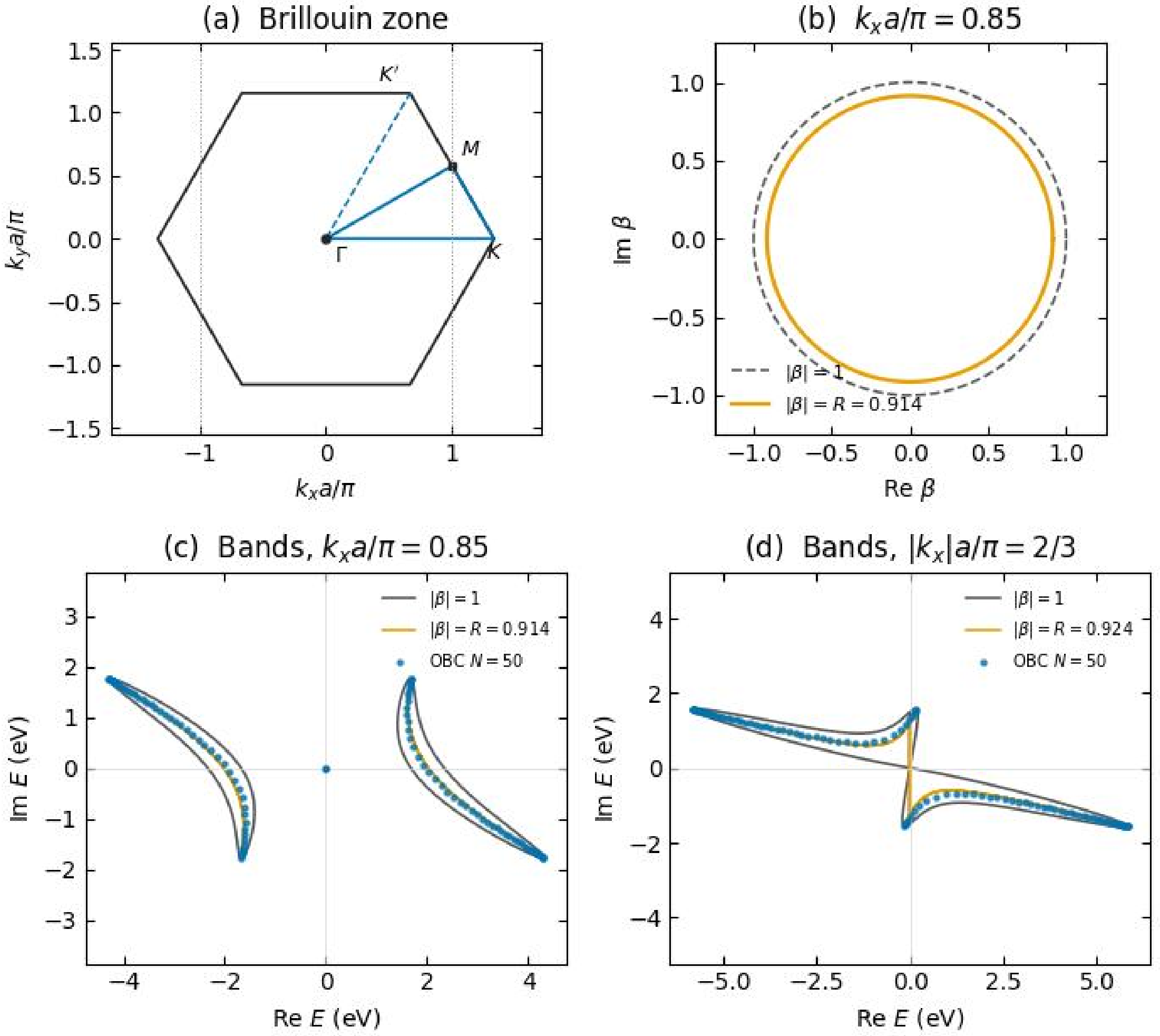

**FIG. 6** Brillouin zone, GBZ, and their bands at $\epsilon = 0, B = -1.5$ eV. (a) Hexagonal Brillouin zone; solid: $\Gamma$–$K$–$M$–$\Gamma$; dashed: $\Gamma$–$K'$; vertical dotted lines: ribbon zone $|k_x|a/\pi = \pm 1$. $M$ is at $(k_x a/\pi, k_y a/\pi) = (1,1/\sqrt{3})$; $K'$ is at $E = 0$. (b) $k_x a/\pi = 0.85$: dashed unit circle (periodic transverse phase), solid circle GBZ with $R = 0.914$. (c) Energy images: gray $|\beta| = 1$, minimum modulus 1.53 eV; orange $|\beta| = R$, minimum modulus 1.81 eV; blue: open-boundary eigenvalues at $N = 50$. (d) Folded momentum $|k_x|a/\pi = 2/3$, $R = 0.924$: the gray image passes through $E = 0$; orange minimum modulus 0.86 eV; blue: open-boundary eigenvalues; near-zero pair at the origin, off the orange curve.

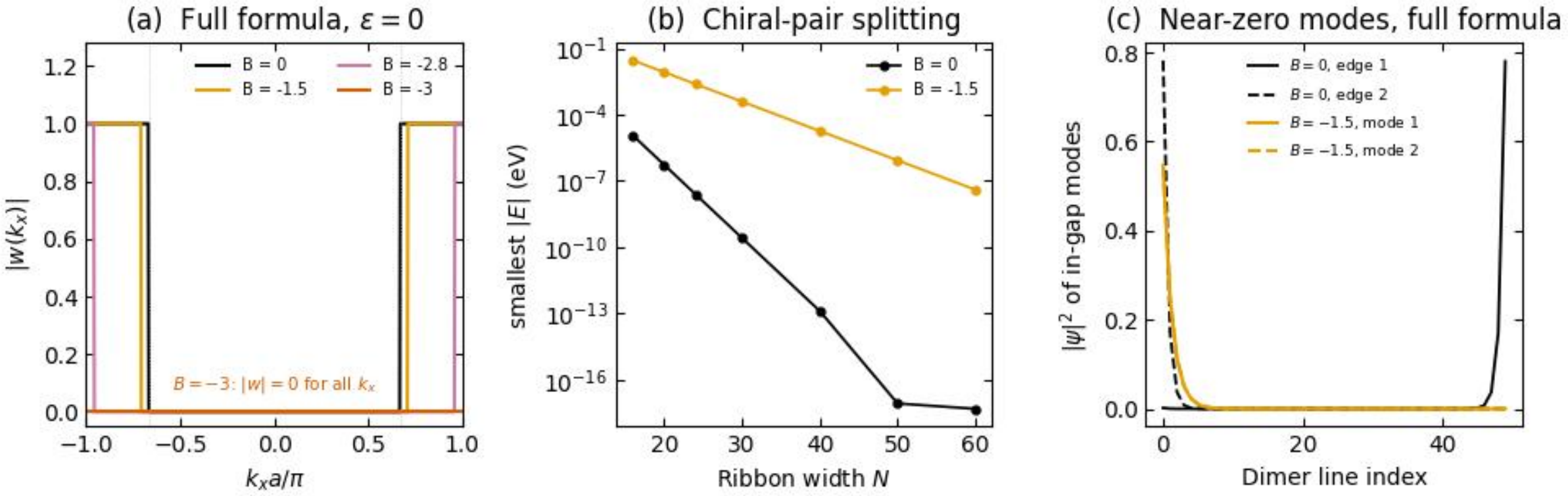

**FIG. 7** Winding and edge modes at $\epsilon = 0$. (a) $|w| = 0$ or 1; dotted lines: Hermitian window edges $\pm 2/3$; roots of $|u||v| = |p||q|$ are $\pm 0.707$ at $B = -1.5$ eV and $\pm 0.959$ at $B = -2.8$ eV; at $B = -3$ eV, $|w| = 0$ on the whole one-dimensional zone. (b) Smallest modulus versus width $N$ at $k_x a/\pi = 0.85$. (c) Two right eigenvectors at $N = 50$: at $B = 0$, centered at $n = 0.28$ and $48.6$; at $B = -1.5$ eV, their line densities coincide at $n = 0$.

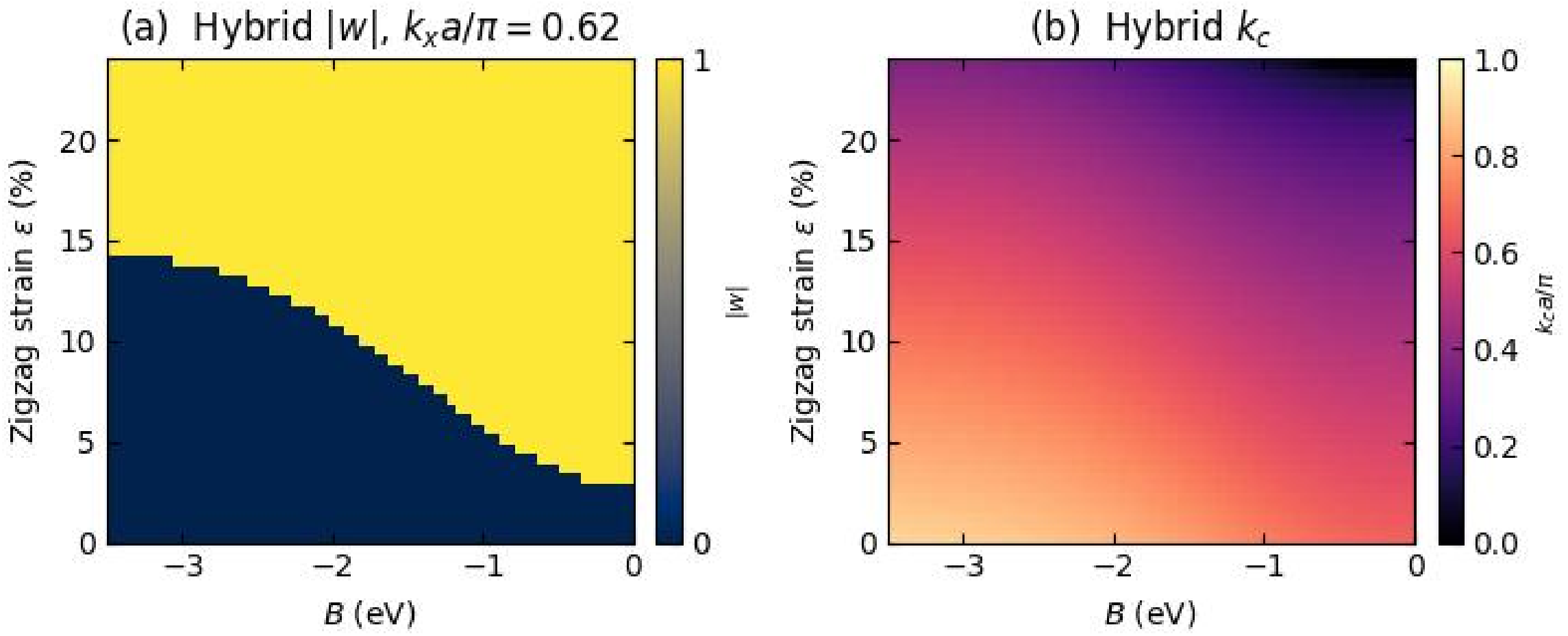

**FIG. 8** Winding of the hybrid prescription, with $B$ in eV. (a) $|w|$ at $k_x a/\pi = 0.62$ using 71 sampled values of $B \in [-3.5,0]$ and 49 sampled values of $\epsilon \in [0,0.24]$. (b) Positive branch of the critical momentum on the same grid. At $B = 0$ and 24% strain, the boundary is at the zone center, with a root of 0.202.

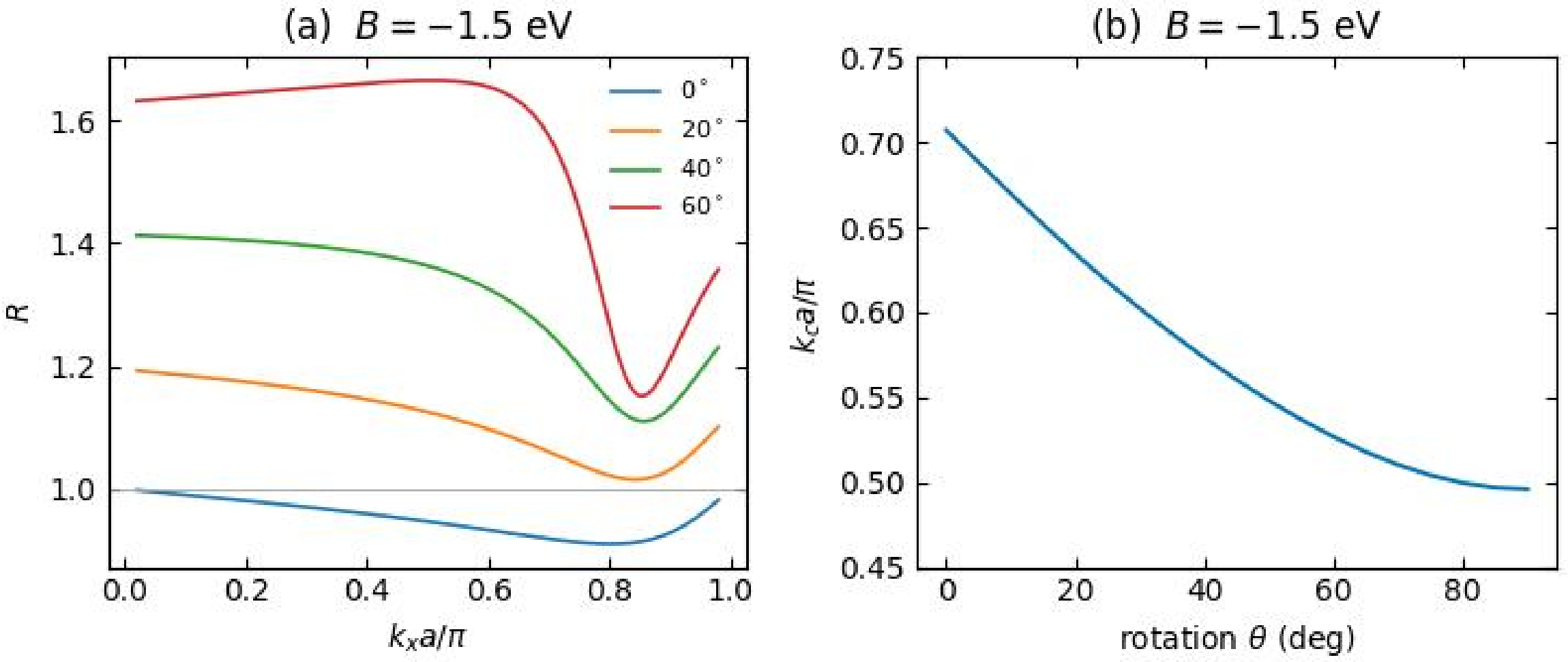

**FIG. 9** $(B, k_x)$ plane of the Tan–Bo hopping at $\epsilon = 0$, $D = 0$, both signs of $B$. White dashed lines: first closing at $\pm B_* = \pm 2.812$ eV. (a) Winding for $|B| \leq 16$ eV; edge window closes onto the zone boundary at $\pm B_*$; at $|B| = 11.236$ eV, an interior interval re-enters, first at $k_x a/\pi = 0.343$. (b) Same winding for $|B| \leq 4$ eV. (c),(d) Radius on the same ranges; changing the sign of $B$ leaves $R$ unchanged.

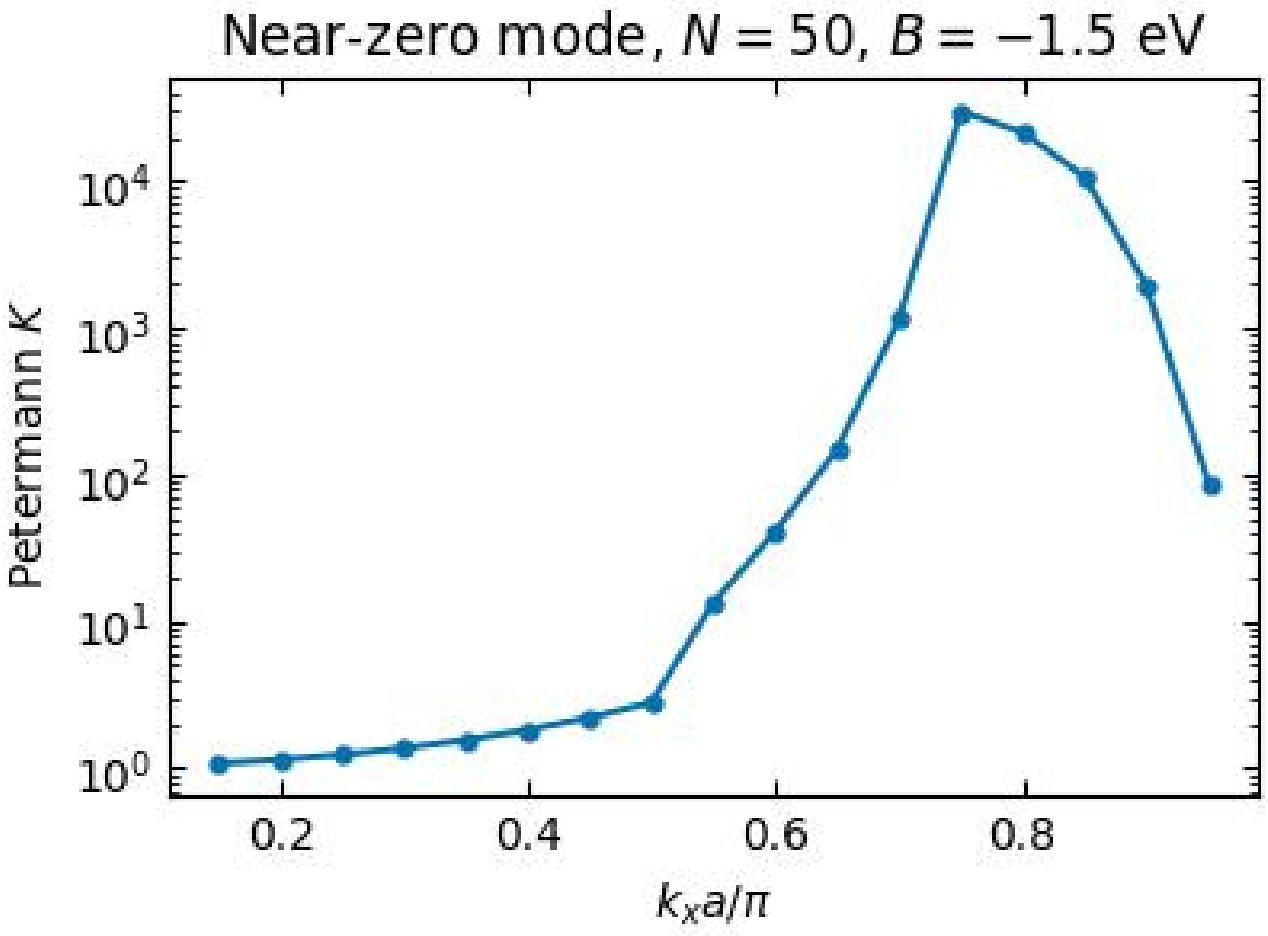

**FIG. 10** Laboratory axes rotated relative to the lattice, with the Bloch phase kept in the crystal frame, at $B = -1.5$ eV and $\epsilon = 0$. (a) GBZ radius; at $k_x a/\pi = 0.85$, radii at $0^\circ, 20^\circ, 40^\circ, and\ 60^\circ$ are 0.914, 1.016, 1.111, and 1.152; the radius crosses 1 between $0^\circ$ and $20^\circ$. (b) Positive branch of the critical momentum (root of $|u||v| = |p||q|$): 0.707 at $0^\circ$, 0.527 at $60^\circ$, and 0.496 at $90^\circ$.

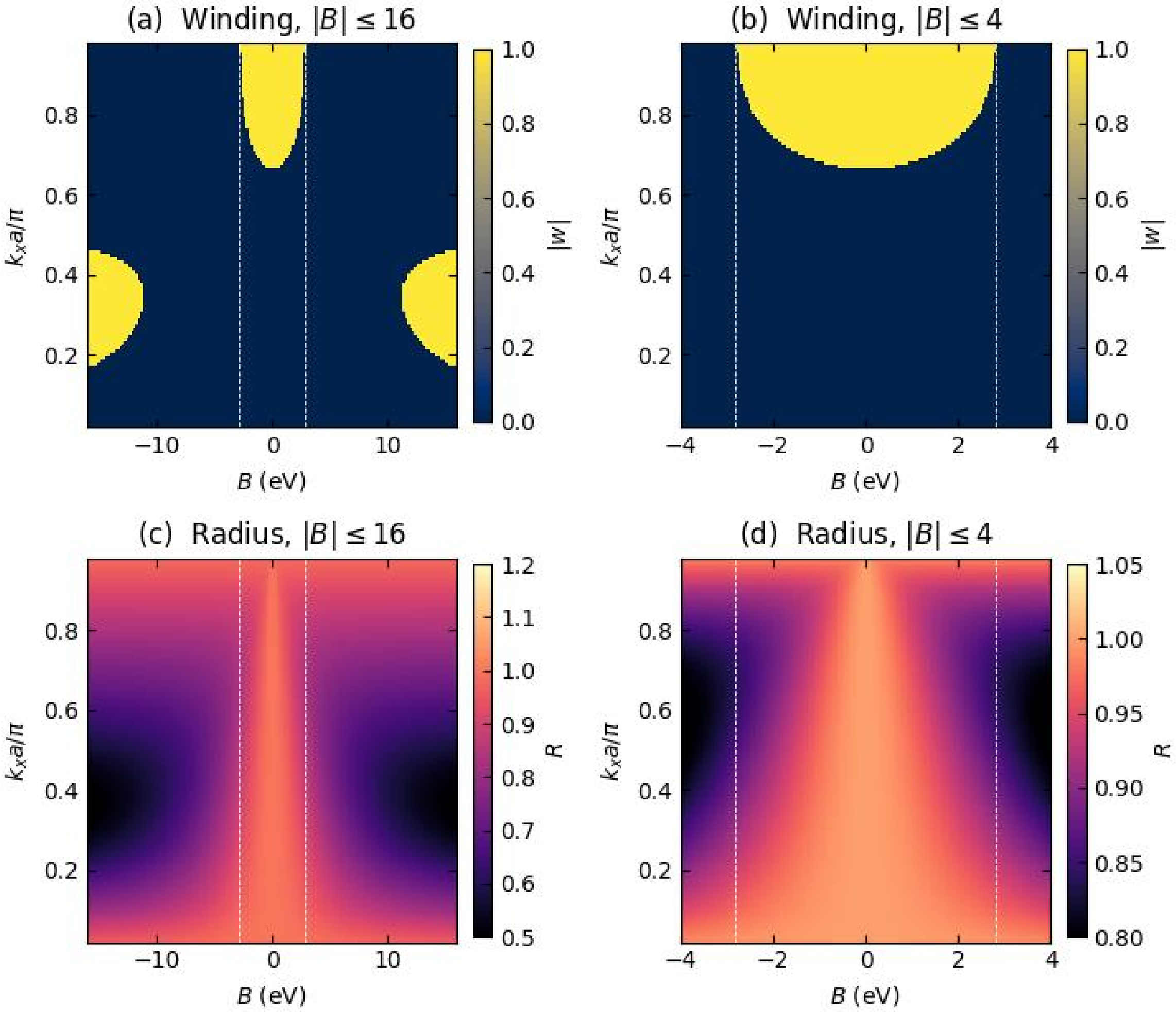

**FIG. 11** Petermann factor $K = 1/\left|\psi_L^\dagger \psi_R\right|^2$ of the smallest-modulus state at $N = 50$, $B = -1.5$ eV, and $\epsilon = 0$; left and right vectors normalized in the Euclidean norm. The Petermann factor reaches its maximum just inside the window, near $k_c a/\pi = 0.707$, and approaches 1 outside the window.

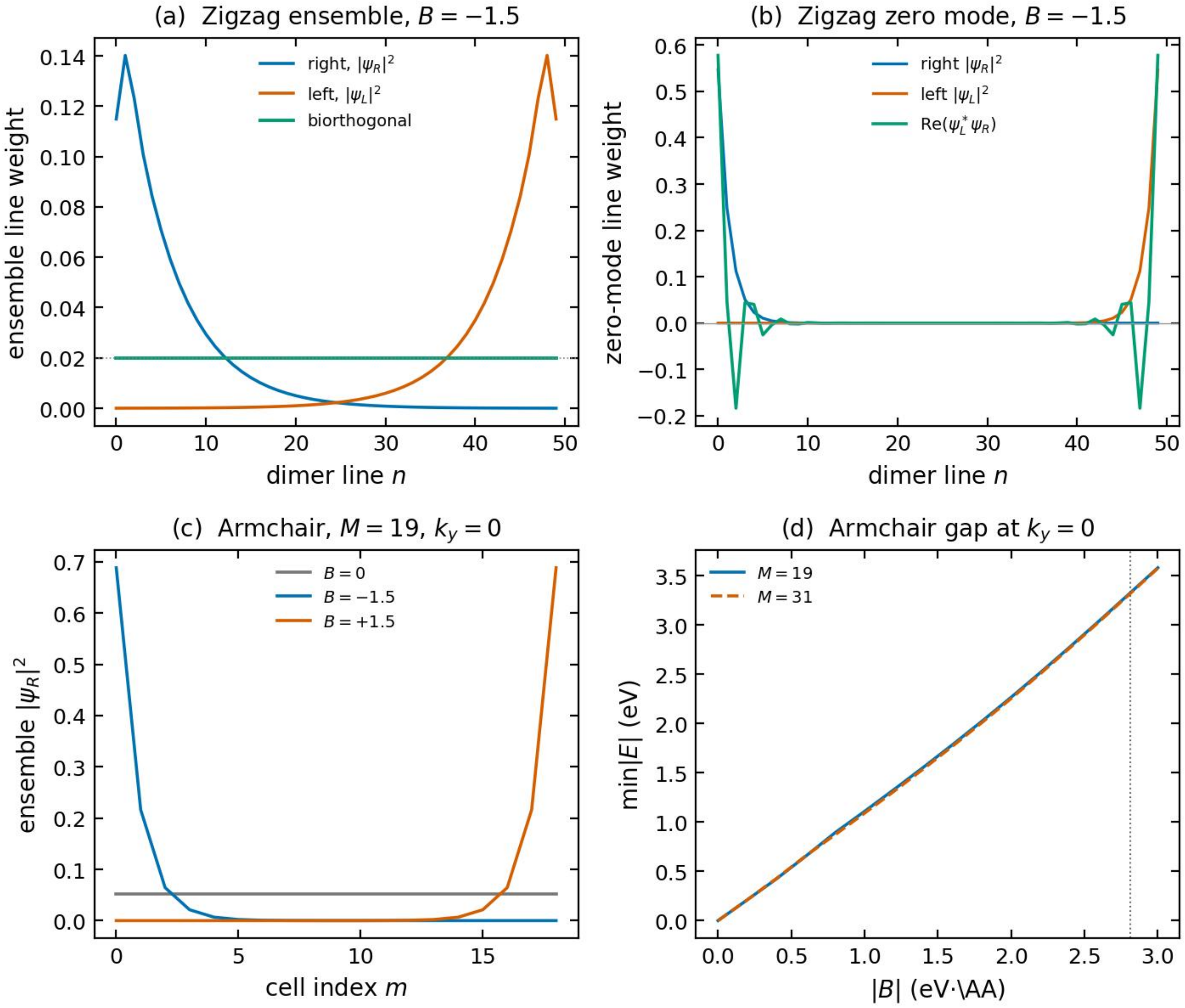

**FIG. 12** Biorthogonal weight and armchair open boundary at $\epsilon = 0$, with $B$ in eV. (a) Zigzag ribbon, $N = 50$, $k_x a/\pi = 0.85$, $B = -1.5$ eV: blue mean right-vector density, orange mean left-vector density, green mean biorthogonal weight ($1/50$ per dimer line). (b) Near-zero pair at the same parameters: right line density 0.547 at $n = 0$, left 0.547 at $n = 49$, and biorthogonal weight 0.578 at both ends. (c) Armchair ribbon, $M = 19$, $k_y = 0$: mean right-vector density; at $B = 0$ each cell is $1/19$; $B = -1.5$ eV at $m = 0$, $B = +1.5$ eV at $m = 18$. (d) Minimum modulus at $k_y = 0$; dotted line: $B_* = 2.812$ eV; at $B = -1.5$ eV, 1.669 eV for $M = 19$, and 1.653 eV for $M = 31$.

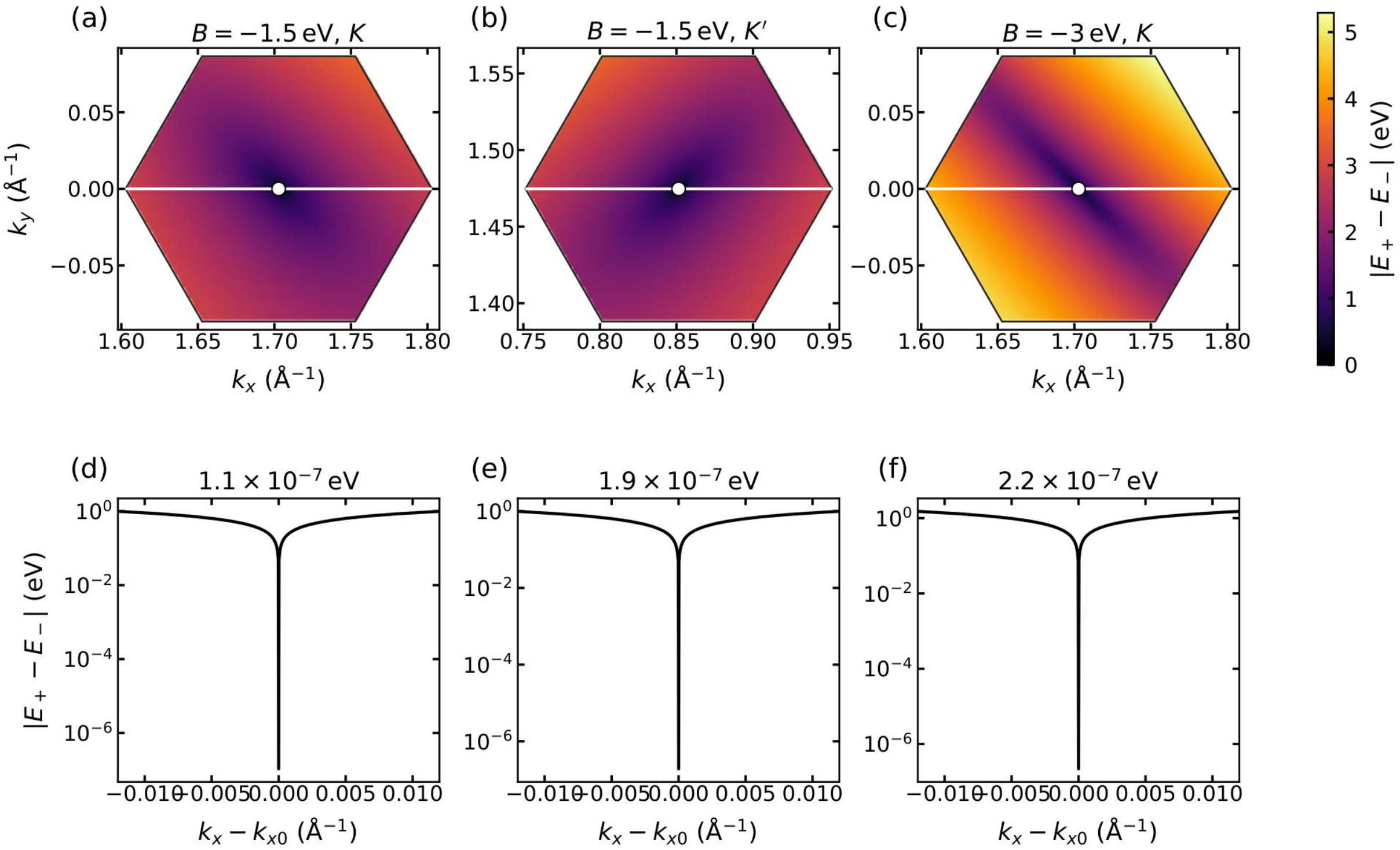

**FIG. 13.** Complex gap $|E_+ - E_-|$ of **Eq. (3)** at $\epsilon = 0$ on the two-dimensional periodic lattice. The white dot in each upper panel is the minimum of the complex gap in that window, and each column places it on a valley. The window is a regular hexagon with vertices 0.10 Å$^{-1}$ from the center. The white line is the fixed-$k_y$ cut through the dot; the three values of $k_y$ are 0, 1.47463, and 0 Å$^{-1}$. The lower row is the complex gap along $k_x$ over $\pm 0.012$ Å$^{-1}$, on a logarithmic axis, and its title is the minimum on that cut. Table 8 lists the points in the figure and K′ at $B = -3$ eV.

## Tables

**Table 1.** The three nearest-neighbor hoppings of **Eq. (3)** at $B = -1.5$ eV in equilibrium geometry. The moduli match the bar heights for $B = -1.5$ in Fig. 3(a); the last column is the non-Hermitian residual $|t(-\delta) - t(\delta)^*|$.

| **Bond** | $\boldsymbol{t(\delta)}$ | $\boldsymbol{t(-\delta)}$ | $\boldsymbol{\lvert t(-\delta) - t(\delta)^*\rvert}$ |
| --- | --- | --- | --- |
| $\delta_1$ | $-3.713 + 0.528i$ | $-1.884 - 0.528i$ | 1.828 |
| $\delta_2$ | $-1.884 + 0.528i$ | $-3.713 - 0.528i$ | 1.828 |
| $\delta_3$ | $-2.798 - 1.056i$ | $-2.798 + 1.056i$ | 0 |

**Table 2.** Radius and skin length of **Eq. (3)** at $\epsilon = 0$ and $k_x a/\pi = 0.85$, consistent with the four circles in Fig. 4(a). $B$ is in eV; the Å column is the number of dimer lines multiplied by the spacing 2.130 Å. At $B = 0$, $R = 1$, and $\xi$ diverges.

| $\boldsymbol{B}$ | $\boldsymbol{R}$ | $\boldsymbol{\xi}$ **(dimer lines)** | $\boldsymbol{\xi}$ **(Å)** |
| --- | --- | --- | --- |
| 0 | 1 | $\infty$ | — |
| $-0.75$ | 0.957 | 22.9 | 48.7 |
| $-1.5$ | 0.914 | 11.1 | 23.7 |
| $-3$ | 0.885 | 8.16 | 17.4 |

**Table 3.** Finite-width results of Eq. (3) at $B = -1.5$ eV, $\epsilon = 0$, and $k_x a/\pi = 0.85$. The analytic skin length is 11.13 dimer lines. The distance to the GBZ energy image is the median after removing the two eigenvalues of smallest modulus. The centers of the right and left are averaged over all eigenstates. The near-zero column is the modulus of the chiral pair $\pm E$.

| $\boldsymbol{N}$ | **Density fit (lines)** | **Median distance to GBZ image (eV)** | **Near-zero** $\boldsymbol{\lvert E \rvert}$ **(eV)** | **Right/left mean center** |
| --- | --- | --- | --- | --- |
| 30 | 10.94 | $1.7 \times 10^{-2}$ | $3.9 \times 10^{-4}$ | 5.14 / 23.86 |
| 50 | 11.13 | $1.0 \times 10^{-2}$ | $8.5 \times 10^{-7}$ | 5.45 / 43.55 |
| 80 | 11.36 | $6.3 \times 10^{-3}$ | $8.8 \times 10^{-11}$ | 5.60 / 73.40 |

**Table 4.** Zigzag-axis strain at $B = -1.5$ eV and $k_x a/\pi = 0.85$. The first three rows use Eq. (3), and the last three rows use Eq. (7). For the full formula at 6% strain, $R = 0.934$, the same as the zigzag row in Table 5.

| **Prescription** | $\boldsymbol{\epsilon}$ | $\boldsymbol{R}$ | $\boldsymbol{\xi}$ **(dimer lines)** | **Skin edge** |
| --- | --- | --- | --- | --- |
| Eq. (3) | 0 | 0.914 | 11.1 | $n = 0$ |
| Eq. (3) | 3% | 0.923 | 12.5 | $n = 0$ |
| Eq. (3) | 6% | 0.934 | 14.7 | $n = 0$ |
| Eq. (7) | 0 | 1.775 | 1.74 | $n = N - 1$ |
| Eq. (7) | 3% | 1.945 | 1.50 | $n = N - 1$ |
| Eq. (7) | 6% | 2.189 | 1.28 | $n = N - 1$ |

**Table 5.** Results for two uniaxial strains are calculated using Eq. (3) at $B = -1.5$ eV and $k_x a/\pi = 0.85$. $k_c$ is a root of $|u||v| = |p||q|$. The unstrained row has $R = 0.914$, as in Table 2, and the zigzag 6% row matches Table 4.

| **Strain** | $\boldsymbol{\epsilon}$ | $\boldsymbol{R}$ | $\boldsymbol{\xi}$ **(dimer lines)** | $\boldsymbol{k_c a/\pi}$ |
| --- | --- | --- | --- | --- |
| None | 0 | 0.914 | 11.1 | $\pm 0.707$ |
| Zigzag | 3% | 0.923 | 12.5 | $\pm 0.647$ |
| Zigzag | 6% | 0.934 | 14.7 | $\pm 0.588$ |

| Strain | $\epsilon$ | $R$ | $\xi$ (dimer lines) | $k_c a/\pi$ |
| --- | --- | --- | --- | --- |
| Armchair | 3% | 0.911 | 10.8 | $\pm 0.746$ |
| Armchair | 6% | 0.909 | 10.5 | $\pm 0.783$ |

**Table 6.** Comparison with earlier theoretical work. The column for this paper is taken from the diagonalization of Eq. (3) at $\epsilon = 0$; unless another momentum is noted, $k_x a/\pi = 0.85$.

| Reference | Quantity compared | Result of this paper |
| --- | --- | --- |
| Yao and Wang[1] | The GBZ of the SSH model is a circle; zero-energy modes are determined by the winding on that circle, and bulk states hug the edge | $R = \sqrt{\lvert pv/(uq)\rvert}$; at $B = -1.5$, $\xi = 11.1$ dimer lines |
| Yokomizo and Murakami [2] | The GBZ is given by $\lvert\beta_M\rvert = \lvert\beta_{M+1}\rvert$; the continuum reproduces a long open chain | For this ribbon, $M = 1$; the open-boundary eigenvalues at $N = 50$ lie on the GBZ energy image |
| Okuma et al. [3] | The skin effect comes from the point-gap winding of the periodic-boundary spectrum | Fig. 3(d): the open-boundary spectrum lies on the GBZ image inside the periodic-boundary loop |
| Nakada et al. [5] | The Hermitian zigzag edge has a Fermi-level band; the window lies on one side of the zone boundary | At $B = 0$ the window is $\lvert k_x\rvert a/\pi > 2/3$, and the zero-energy modes sit on opposite edges |
| Pereira et al.[27] | Along the zigzag direction, above approximately 20%, the bulk gap opens only after the Dirac points merge | At $B = 0$, $k_c a/\pi = 0.202$ at 24% strain, and the window widens |
| Ezawa [11] | Under chiral symmetry, zero-energy modes remain in the skin states and are pushed to one side by nonreciprocity | At $B = 0$ they sit on opposite edges; at $B = -1.5$ they sit at $n = 0$, and at finite width they are $\pm E$ |
| Tang et al. [28] | In a rhombus honeycomb circuit, corner states compete with the skin effect, and the topology is described by the GBZ winding | The bulk $\xi$ is 22.9, 11.1, and 8.16 dimer lines |
| Li et al[13] | In photonic graphene quantum dots, zigzag and armchair edges respond differently to nonreciprocity | The zigzag window first closes at $\lvert B\rvert = 2.812$ eV and re-enters at $\lvert B\rvert = 11.236$ eV; the armchair minimum modulus is 1.669 eV at $B = -1.5$ eV |

**Table 7.** Comparison with recent photonic and circuit work. The second column summarizes the phenomenon reported in the original paper, and the third column presents the corresponding quantity calculated from Eq. (3) at zero strain.

| Reference | Their quantity | Corresponding quantity here |
| --- | --- | --- |
| Xie et al. [14] | Next-nearest-neighbor nonreciprocity makes $K$ and $K'$ Dirac cones with opposite lifetimes; boundary absorption suppresses the skin effect | Nearest-neighbor $\varphi(w) = A + B/w$ turns $K$ into a Jordan block at $E = 0$, and the point gap remains closed |
| Jiang et al. [15] | Chiral edge states are collected at corners while the bulk can remain extended; the non-Hermiticity can sit only on the boundary | The continuum itself hugs the edge: at $B = -1.5$ eV and $N = 50$, the chiral pair sits at $n = 0$ with energy $\pm 8.5 \times 10^{-7}$ eV |

| **Reference** | **Their quantity** | **Corresponding quantity here** |
| --- | --- | --- |
| Song et al. [16] | Non-Hermitian SSH in the synthetic-frequency dimension: skin effect, edge states, and chiral Zener tunneling | Two nonreciprocal ratios at the same $k_x$, and open-boundary eigenvalues generally have a nonzero imaginary part |
| Chen et al. [17] | Gain and loss on rods; a PT threshold near $\gamma = 1.3$, below which the spectrum is real | For $B \neq 0$, open-boundary eigenvalues generally have a nonzero imaginary part; at finite width the near-zero modes are $\pm E$ |
| Li et al. [18] | Effective Hamiltonian of a gain–loss domain wall and the higher-order states it induces | The non-Hermiticity comes from $\varphi(w)$ and is distributed uniformly over the slanted bonds |

**TABLE 8.** Minima of the complex gap in Fig. 13, together with K′ at $B = -3$ eV. $k_x$ and $k_y$ are in $Å^{-1}$. The complex gap and the nonzero singular value are in eV. All four points have rank 1 and right-eigenvector overlap 1.

| $B$ | point | $k_x$ | $k_y$ | $\lvert E_+ - E_- \rvert$ | nonzero singular value |
| --- | --- | --- | --- | --- | --- |
| −1.5 | K | 1.70276 | 0 | $1.1 \times 10^{-7}$ | 3.167 |
| −1.5 | K′ | 0.85138 | 1.47463 | $1.9 \times 10^{-7}$ | 3.167 |
| −3 | K | 1.70276 | 0 | $2.2 \times 10^{-7}$ | 6.334 |
| −3 | K′ | 0.85138 | 1.47463 | $2.9 \times 10^{-7}$ | 6.334 |

**TABLE 9.** Complex gap, phase rigidity, and geometric multiplicity of the $2 \times 2$ matrix at K and K′. Energies are in eV. The geometric multiplicity uses a rank threshold of $10^{-6}$ eV. For $B \neq 0$ the four rows have algebraic multiplicity 2 and right-eigenvector overlap 1. For $B = 0$ the algebraic multiplicity is also 2; the right-eigenvector overlap is 0 at K and 0.039 at K′.

| $B$ | point | gap | $\Delta$Re | $\Delta$Im | rigidity | geom. mult. |
| --- | --- | --- | --- | --- | --- | --- |
| 0 | K | $9 \times 10^{-16}$ | $9 \times 10^{-16}$ | 0 | 1 | 2 |
| 0 | K′ | $5 \times 10^{-15}$ | $5 \times 10^{-15}$ | 0 | 0.999 | 2 |
| −1.5 | K | $1.1 \times 10^{-7}$ | $2.7 \times 10^{-8}$ | $1.0 \times 10^{-7}$ | $3.3 \times 10^{-8}$ | 1 |
| −1.5 | K′ | $1.9 \times 10^{-7}$ | $1.6 \times 10^{-7}$ | $9.6 \times 10^{-8}$ | $6.0 \times 10^{-8}$ | 1 |
| −3 | K | $2.2 \times 10^{-7}$ | $2.4 \times 10^{-8}$ | $2.2 \times 10^{-7}$ | $3.4 \times 10^{-8}$ | 1 |
| −3 | K′ | $2.9 \times 10^{-7}$ | $2.3 \times 10^{-7}$ | $1.8 \times 10^{-7}$ | $4.6 \times 10^{-8}$ | 1 |

**TABLE 10.** The pair $\pm E$ of the monolayer at $B = -1.5$ eV after a shift $q$ from K along $k_x$. $q$ is in $Å^{-1}$, $E$ and $|E|$ are in eV, and $|E|^2/q$ is in $eV^2 \cdot Å$.

| $q$ | $E$ | $\lvert E \rvert$ | $\lvert E \rvert^2/q$ |
| --- | --- | --- | --- |
| 0.001 | ±(0.118 + 0.082i) | 0.1436 | 20.62 |
| 0.010 | ±(0.375 + 0.255i) | 0.4535 | 20.57 |

## Appendix: Nonzero entries of the open-boundary matrix

Let the row index be $n = 0, \ldots, N - 1$, with $A_n$ at position $2n$ and $B_n$ at position $2n + 1$. For every $n$,

$$H_{A_n,B_n} = u(k_x), \qquad H_{B_n,A_n} = v(k_x). \qquad (26)$$

For every $n \geq 1$,

$$H_{A_n,B_{n-1}} = p, \qquad H_{B_{n-1},A_n} = q. \qquad (27)$$

All other matrix elements are zero; $u, v, p, and\ q$ are defined in the main text. At $N = 50$, the matrix is a $100 \times 100$ complex matrix. The right eigenvectors in Fig. 3 are normalized in the Euclidean norm. The line density is the sum of the probabilities on the two sublattices of one dimer line.

## Acknowledgements

This study was financially supported by research grants from the Science and Technology Research Project of Fuling District, Chongqing (Grant Nos. FLKJ-2024BAG5128 and FLKJ2026AAG2033), the Science and Technology Research Program of the Chongqing Municipal Education Commission (Grant No. KJZD-K202501406), the Program of the Chongqing Municipal Education Commission (Grant No. KJQN-202401420), and the Science and Technology Research Project of Fuling District, Chongqing (Grant No. FLKJ-2024BAG5133).